\documentclass{article}
\usepackage[letterpaper,top=2cm,bottom=2cm,left=3cm,right=3cm,marginparwidth=1.75cm]{geometry}

\RequirePackage{amsthm,amsmath,amsfonts,amssymb}
\RequirePackage[authoryear]{natbib}
\RequirePackage[colorlinks,citecolor=blue,urlcolor=blue]{hyperref}
\RequirePackage{graphicx}
\RequirePackage{booktabs} 
\RequirePackage{algorithm} 
\RequirePackage{algpseudocode} 
\RequirePackage{subcaption}
\RequirePackage{array}
\RequirePackage{orcidlink}
\RequirePackage{placeins}
\RequirePackage{pdfpages}

\newcommand{\Nnonneigh}[1]{N_{\text{NN}}(#1)} 
\newcommand{\Nmergenonneigh}[2]{N_{\text{NNb}}(#1, #2)} 
\newcommand{\Nneigh}[1]{N_N(#1)} 
\newcommand{\Pneigh}[1]{P_N(#1)} 
\newcommand{\code}[1]{\texttt{#1}} 

\numberwithin{equation}{section}
\theoremstyle{plain}
\newtheorem{theorem}{Theorem}

\title{Towards Morphological Neutrality in Spatial Clustering: Identifying and Correcting Clumpiness Bias in ClustGeo}

\author{
    Matthew Parker \textsuperscript{1, *} \orcidlink{0009-0006-8136-0551},
    Duncan Lee   \textsuperscript{1} \orcidlink{0000-0002-6175-6800},
    Nema Dean \textsuperscript{1} \orcidlink{0000-0002-5080-2517}  
     \vspace{0.5cm} \\ 
    \textsuperscript{1}School of Mathematics and Statistics, University of Glasgow \\
    \textsuperscript{*}Corresponding author email - m.parker.2@research.gla.ac.uk \\
}
\date{}

\begin{document}
\maketitle

\begin{abstract}

For areal unit data, spatial clustering methods allow users to identify spatially contiguous groups of similar observations, which is useful in many environmental, ecological and epidemiological applications where hot-spots need to be detected. ClustGeo is one of the most commonly used spatial clustering algorithms for this purpose, but in this paper we prove it has a morphological bias towards rounded `clumpy' spatial clusters. We then correct that bias by proposing a novel generalisation of the algorithm called GenClustGeo, which is neutral with regards to creating clusters of  different shapes. We then demonstrate via empirical simulation analyses that our generalised algorithm leads to improved cluster recovery compared to other commonly used algorithms, before applying it to a new study identifying hot-spots of elevated risk regions for self-reported poor health in Glasgow in 2022 at the small-area scale. 

\end{abstract}

\maketitle

\section{Introduction}
Clustering is an exploratory analysis technique for partitioning data into sub-groups of similar observations, and it is routinely applied in fields such as environmental science \citep{morelli_multidimensional_2025}, ecology \citep{pang_clustering_2023}, and epidemiology \citep{anderson_identifying_2014}. In spatial areal data applications the observations relate to $N$ non-overlapping areal units, for which spatially contiguous clusters are typically preferred \citep{guenard_hierarchical_2022}. By spatially contiguous, we mean that it is possible to move between any two areas within a cluster simply by traversing a path between pairs of neighbouring areas (those that share a common border) within that cluster. One important application for spatial areal-unit clustering is disease mapping, which aims to understand the geographic distribution of disease risk across a city or country. A common modelling goal in this context is to identify clusters of spatially contiguous areal units that exhibit elevated disease risks, so that interventions can be targeted at sub-regions with the greatest need. Applying non-spatial clustering algorithms to these data is likely to result in clusters that comprise areal units dispersed throughout the study region, rather than being geographically concentrated in a small number of areas. Not only are such clusters sub-optimal in terms of spatially targeting health resources, they are also likely to be an artifact of the high levels of noise in the observed data rather than a reflection of the true locations of the high-risk areas. This is because population-level disease risk is summarised by a standardised prevalence ratio (SPR), which suffers from high noise at the small-area scale when the disease is rare or the population at risk is small \citep{lawson_bayesian_2017}. As a result, the development of spatially adjusted clustering algorithms that incorporates the spatial structure in the data is strongly motivated.

\par

One clustering algorithm that has been adapted for this purpose is agglomerative hierarchical clustering (AHC, \cite{mousavi_hierarchical_2024}), which initially assigns each observation to its own cluster before merging the two most similar clusters at each iteration of the algorithm. The algorithm finishes after $N$ iterations when there is one large cluster containing all of the data, and the user chooses the optimal cluster structure from the set of $N$ candidates by visual inspection of the cluster dendrogram or by using a numeric criteria such as the average silhouette width. A number of spatially adjusted AHC algorithms have been proposed in the literature, which either enforce or simply encourage the clusters to be spatially contiguous. A popular variant of the former was proposed by \cite{anderson_identifying_2014}, which is hereafter termed the Anderson spatially constrained AHC (ASCAHC) algorithm. The algorithm enforces contiguity by only allowing spatially contiguous clusters to be merged at each stage of the algorithm, which can lead to sub-optimal results in high-noise scenarios where not all areal units within a real high-risk cluster will exhibit high SPR values.  Alternatively, the \emph{ClustGeo} algorithm proposed by \cite{chavent_ClustGeo_2018}  encourages but does not enforce spatial contiguity, by penalising the merging of clusters that are not spatially close. The algorithm achieves this by measuring cluster dissimilarity as a linear combination of covariate and spatial linkage measures balanced by a mixing parameter $\alpha$.  The original paper restricts the covariate and spatial linkages to be Ward’s linkage \citep{ward_hierarchical_1963}, and the impact of this choice on the resulting cluster morphology (size and shape) is yet to be studied rigorously.

\par

As Ward’s linkage is based upon the cluster sum of squares, it tends to produce equally sized, spherically shaped clusters \citep{everitt_cluster_2011} that may not always be reasonable for spatial data. In the disease mapping context that motivates this paper, the shape of a cluster will be determined by numerous factors, including the geographical partitioning of the study region into non-overlapping sub-regions, as well as any underlying physical barriers or point sources that influence the spread of disease or the formation of homogenous communities. Here, we distinguish in general terms between stringy and clumpy spatial clusters, with a stringy cluster being a long-thin grouping of contiguous areal units. Stringy high-risk clusters occur naturally in urban settings where two different communities are separated by a physical barrier such as a river or railway line, which hence prevents the communities from mixing. For example, \cite{Mitchell2014} showed the influence of physical barriers on poverty and community formation, while \cite{maguire2016residential} quantified the impact of Peace Walls in Northern Ireland on elevated rates of mental ill health. In contrast,  areal units belonging to a clumpy cluster share multiple connections with other units in the same cluster, giving them a rounded appearance. Clumpy high-risk clusters naturally occur around a point source of harmful exposures, such as hazardous-waste landfill sites \citep{dolk1998} or  coal fired power plants \citep{Kushta2021}. 

\par

As different morphologies of spatial clusters are likely to  be present in disease risk surfaces, it is vital to understand whether spatial clustering algorithms exhibit any inherent biases towards finding clusters of particular sizes or shapes. This need to understand the behaviour of clustering algorithms was highlighted for non-spatial data by  \cite{hennig_how_2013}, who remarked that choosing an appropriate clustering algorithm requires the user to specify the type of clusters they are looking for. In this paper we address this question for the popular ClustGeo algorithm \citep{chavent_ClustGeo_2018}, and provide two novel contributions to understanding and improving its spatial properties. The first is a mathematical proof of the morphological biasedness of ClustGeo towards clumpy spatial clusters, which illustrates that it is sub-optimal for finding stringy clusters that arise, for example, from the presence of physical barriers. Our second contribution is a generalisation of the ClustGeo algorithm that we call \emph{GenClustGeo}, which relaxes the requirement to use  Ward's linkage and instead proposes an alternative connectedness spatial linkage measure that is neutral towards spatial cluster shape. 

\par

Our theoretical results are presented in Sections \ref{sec:chp3-ClustGeo-limitations} and \ref{sec:chp3-GenClustGeo}, which respectively prove the morphological biasedness of ClustGeo and introduce the new GenClustGeo algorithm. Before that, we introduce the motivating study focusing on self-reported poor health in Glasgow in 2022 in Section \ref{sec:chp3-motivating-data}, as well as briefly reviewing the non-spatial AHC, ASCAHC and ClustGeo algorithms in Section \ref{sec:chp3-reveiw-methods}. The theoretical results are followed by a simulation study in Section \ref{sec:chp3-simulation-study}, which illustrates the superiority of GenClustGeo over ClustGeo at identifying different shaped spatial clusters. The paper then presents the results from the motivating study in Section \ref{sec:chp3-real-data-analysis}, before concluding in Section \ref{sec:chp3-discussion} with a summary of the implications of the results and highlighting potential directions for future research.  

\section{Motivating study}
\label{sec:chp3-motivating-data}
A national census of Scotland's population is carried out every 10 years by the National Records of Scotland (NRS), with the most recent one being conducted in 2022. The resulting data gives the Scottish Government a rich snapshot of its whole population once every decade, giving vital insight into the current state of the nation's age-sex-ethnic profile, health and life expectancy, socio-economic deprivation and educational attainment. Further details about the census as well as access to the resulting data can be found at \url{https://www.scotlandscensus.gov.uk/}. 

\par 

Here, our interest lies in understanding the volume and distribution of people living in poor general health, focusing on which areas exhibit the highest rates of poor health as well as the level of inequality in poor health between different communities. This information is obtained from the census question ``\textit{how was your health in general?}'' which asks individuals to self-report their overall health into one of the following categories: ``Very Good'', ``Good'', ``Fair'', ``Bad'' or ``Very Bad'' \citep{scotlands_census_general_2022}. We represent poor health in this study by those who answered ``Bad'' or ``Very Bad'', but these data are not available at an individual-level to protect people's privacy and confidentiality.  Instead, the numbers of people answering in each category are available at a small-area geography called Data Zones (DZ), which were designed by the Scottish Government and contain between 500-1,000 residents. DZs were designed to represent homogeneous communities, and where possible they respect physical boundaries such as rivers and railway lines \citep{scottish_government_data_2025}. Our study focuses on the $N = 786$ DZs that make up the city of Glasgow containing around 650,000 residents, because it is internationally recognised as having poor health  in excess of what is explained by socio-economic deprivation. For details, see the literature on the \textit{The Glasgow effect}, such as \cite{walsh_investigating_2010}. 

\par

The data summarising the prevalence of self-reported poor health in the $i$th DZ comprise $(Y_i, e_i)$, where $Y_i$ is the number of people in the $i$th DZ who responded to the census as having ``Bad'' or ``Very Bad'' health. This count will depend on the size and age-sex demographics of the population living in the $i$th DZ, so $e_i$ is the indirectly standardised expected number of people living in poor health in the $i$th DZ  computed using national age-sex specific rates of poor health. The age-sex adjusted risk of poor health in the i$th$ DZ is computed as a Standardised Prevalence Ratio (SPR) via $\text{SPR}_{i} = Y_i/e_{i}$, where an SPR of 1 indicates an average risk relative to the Scottish population. Alternatively, an SPR greater than 1, for example 1.1, represents a 10\% increased risk above the Scottish average, while an SPR less than 1 corresponds to a below average risk of living in poor health. 

A histogram and map of the SPR for Glasgow is displayed in Section 2 of the supplementary, material, where a number of spatial clusters with different shapes are evident. Thus, our aim in analysing these data is to use the GenClustGeo algorithm developed in Section \ref{sec:chp3-GenClustGeo} to identify the size and shape of these high-risk clusters, thus enabling healthy lives campaigns such as the \emph{Feel Your Personal Best Campaign} from Public Health Scotland (\url{https://publichealthscotland.scot/news/2022/august/feel-your-personal-best-campaign/}) to be targeted at communities with the greatest burden of poor health.

\section{Review of current hierarchical methods for spatial clustering}
\label{sec:chp3-reveiw-methods}
This section explores hierarchical methods commonly used for clustering areal data.  There are two types of hierarchical clustering, agglomerative or divisive. Agglomerative hierarchical clustering (AHC) is a bottom-up approach which starts with each observation belonging to its own (singleton) cluster and then combines clusters to form new ones. In contrast, divisive hierarchical clustering is a top-down approach which starts with every observation belonging to a single cluster and then splits a cluster into smaller ones. The focus in this paper is on AHC because its step-by-step merging approach means that it is straightforward to implement spatial constraints. After clarifying relevant notation, this section reviews non-spatial AHC, the Anderson spatially constrained AHC(ASCAHC) and ClustGeo algorithms.
\subsection{Notation}
\label{sec:notation}
Consider a dataset, $\mathbf{X} =(\mathbf{x}_1,\cdots, \mathbf{x}_N)$ recorded for $N$ areal units $\{B_1, \cdots, B_N\}$, where each $\mathbf{x}_i = (x_{i1}, \cdots, x_{ip})$ is a vector of $p$ covariates. A clustering is a partition of the data, $\mathbf{X}$, into $K$ groups called clusters, where data within a cluster are similar to each other and dissimilar to other clusters. Let $C_K(k)$ be a set denoting the indices of the observations belonging to the $k$th cluster from a clustering of $K$ total clusters which is denoted as $\mathcal{P}_K = \{C_K(1), \cdots,  C_K(K)\}$ and let $|C_K(k)|$ denote the number of observations in the $k$th cluster. For the purposes of this paper, the clusters $\{C_K(k)\}$ will be non-empty and disjoint. For the ClustGeo and GenClustGeo algorithms, unless otherwise specified, a clustering will be written as $\mathcal{P}_K^{\alpha} = \{C_K^{\alpha}(1), \cdots, C_K^{\alpha}(K)\}$ with the mixing parameter $\alpha$ being included in the superscript to specify a clustering has been obtained for a given value of $\alpha$. 

\par  

A cluster is spatially connected if it is a singleton or any two areas belonging to the cluster are connected by neighbouring areas (sharing a border) within the cluster. A non-contiguous cluster is a cluster that contains spatially disconnected components. Non-spatial clustering algorithms,  ClustGeo and GenClustGeo do not usually output spatially contiguous cluster labels whereas by construction ASCAHC does. To distinguish between number of spatially contiguous and non-contiguous clusters, the notation $K$ is used for the number of non-contiguous clusters and $K_c$ is used for the number of spatially contiguous clusters. Trivially, $K_c \geq K$, implying there may be a small number of non-contiguous clusters with similar data values, but the number of spatially contiguous clusters may be much higher. To split the $K$ non-contiguous clusters into $K_c$ contiguous ones, a post-processing step can be applied using a binary and symmetric neighbourhood matrix, $\mathbf{W}$. For this paper, we use the common border specification for $\mathbf{W}$ which is both binary and symmetric and has entries defined as:
    $$
    w_{ij} = \begin{cases}
    1 & i \sim j, \\
    0 & \text{otherwise},
    \end{cases}
    $$
where $i \sim j$ means that the $i$th and $j$th areas share a common border. To determine the spatially contiguous clusters, $\mathbf{W}$ can be used to check which groups of areas in each non-contiguous cluster are connected by areas that share a common border. Each of these spatially connected components are then labelled as a spatially contiguous cluster. 
\subsection{Non-spatial agglomerative hierarchical clustering}
\label{sec:chp3-hclust}
AHC starts with each observation belonging to its own singleton cluster, that is, the clustering $\mathcal{P}_N$. At each subsequent stage of the algorithm one obtains a clustering of $K-1$ clusters from $K$ clusters by merging the two closest clusters to create a new one. This process continues until every observation is assigned to the same cluster, which is the clustering $\mathcal{P}_1$. At the end there will be $N$ different clusterings returned to the user, $\{\mathcal{P}_1, \cdots, \mathcal{P}_N\}$, where each of the  clusterings are nested inside each other representing a cluster hierarchy. For AHC the user needs to specify both a dissimilarity measure between observations, $\mathbf{x}_i$ and $\mathbf{x}_j$ and between clusters, $C_K(k)$ and $C_K(l)$, the latter is known as a linkage measure. 
\par
A distance metric is a natural way to measure dissimilarity between observations with Euclidean distance being  a common example in practice, which can be  expressed as,  $d(\mathbf{x}_i, \mathbf{x}_j) = ||\mathbf{x}_i - \mathbf{x}_j||_2 = \sqrt{\sum_{m=1}^p(x_{im}- x_{jm})^2}$.
\par A linkage measure is a measure of dissimilarity between two clusters and is denoted as $\delta(C_K(k), C_K(l))$ for clusters $C_K(k)$ and $C_K(l)$. One example of a linkage measure is single linkage which defines the distance between two clusters as the minimum dissimilarity between all the pairs of observations across the two clusters, i.e. 
     $$
    \delta^{single}(C_K(k), C_K(l)) = \min_{i \in C_K(k), j \in C_K(l)} d(\mathbf{x}_i, \mathbf{x}_j).
     $$
Because single linkage uses the minimum dissimilarity between observations, it tends to ``chain" along by adding observations to current clusters and consequently tends to produce elongated clusters \citep{ros_hierarchical_2019} in the covariate space. \par Another linkage measure is Ward's linkage \citep{ward_hierarchical_1963} which can be written as:
\begin{equation}
\label{eq:ward-linkage}
\delta^{Ward}(C_K(k),C_K(l)) = SS({C_{K}(k)  \cup C_K(l)}) - SS(C_K(k)) - SS(C_K(l)).
\end{equation}
Here, $C_K(k) \cup C_K(l)$ is the cluster obtained by merging $C_K(k)$ and $C_K(l)$ and $SS(C_K(k))$ is the cluster sum of squares which can be written as:
    \begin{equation}
    \label{eq:cluster-ss}
    SS(C_K(k)) = \frac{1}{2|C_K(k)|}\sum_{i \in C_K(k)}\sum_{j \in C_K(k)}||\mathbf{x}_i - \mathbf{x}_j||_2^2.
    \end{equation}
Ward's linkage considers the increase in the cluster sum of squares, that is, the loss of homogeneity by merging two clusters. There are many other different types of linkage measure and for brevity they will not be covered here. An account of other standard linkage measures can be found in Section 4.2.2 of \cite{everitt_cluster_2011}. 
\par It is important to note, no matter the linkage measure used, the clusters with the \textbf{smallest }dissimilarity should be merged in each step of AHC, which corresponds to merging the clusters indexed $k,l$ that satisfy:
    $$
    \arg \min_{k,l}\delta(C_K(k), C_K(l)).
    $$
The linkage between each pair of clusters from a clustering of $K$ clusters is stored in a $K \times K$ matrix $\Delta$, where $\Delta_{kl} = \delta(C_K(k), C_K(l))$. Full details of the algorithm to carry out AHC  is outlined in Section 3 of the supplementary material.
\subsection{Anderson spatially constrained (ASCAHC) algorithm \citep{anderson_identifying_2014}}
\label{sec:chp3-anderson}
In order to identify spatially contiguous clusters and estimate the spatial pattern in disease risk, \cite{anderson_identifying_2014} propose a two-stage approach that combines AHC with conditional autoregressive (CAR) models. The first stage of the methodology is a spatially constrained AHC algorithm which is referred to as the Anderson spatially constrained AHC (ASCAHC) algorithm here. The ASCAHC algorithm enforces spatial closeness by only allowing spatially connected clusters to merge at each step of the algorithm. The second stage fits a Bayesian Poisson log-linear model to the covariate data using cluster-specific fixed effects as well as area-specific random effects. In this section, we review the ASCAHC algorithm from stage 1. The statistical model from stage 2 is not considered here because the interest of this paper is solely the identification of spatially contiguous clusters.
\par The covariate data, $\mathbf{X} = (\mathbf{x}_1, \cdots,\mathbf{x}_N)$ are thus clustered using a modified AHC algorithm where spatial constraints are implemented by only allowing the merging of spatially connected clusters, thus, by default the outputted clusters will be spatially contiguous. Consequently, ASCAHC gives the user direct control over the number of spatially contiguous clusters, $K_c$, which is not possible for the other spatial clustering algorithms discussed in this paper. 
The ASCAHC algorithm modifies non-spatial AHC by setting the entries of the cluster dissimilarity matrix for two clusters that are not spatially connected to be $\infty$, that is: 
$$
{\Delta}_{kl} = \begin{cases}
    \delta(C_{K_c}(k), C_{K_c}(l))) & \text{if} \; C_{K_c}(k) \; \text{and} \;  C_{K_c}(l) \; \text{are spatially connected} , \\
    \infty & \text{otherwise}.
\end{cases}
$$
The clusters $C_{K_c}(k)$ and $C_{K_c}(l)$ are said to be spatially connected if they contain at least one pair of areas that share a common border across the two clusters. The algorithm requires the user to specify a linkage measure and then choose the number of spatially contiguous clusters, $K_c$. \cite{anderson_identifying_2014} found that centroid linkage outperformed both Ward's and single linkage for their simulation setup.
\subsection{ClustGeo  \citep{chavent_ClustGeo_2018}}
\label{sec:chp3-ClustGeo}
ClustGeo is an AHC algorithm which encourages rather than enforces the merging of spatially close clusters. The algorithm achieves this by using a mixed linkage measure that is a linear combination of a covariate linkage measure and spatial linkage measure balanced by a mixing parameter $\alpha$, where the choice of both the covariate and spatial linkage are restricted to Ward's linkage. The ClustGeo algorithm is presented slightly differently than the original paper to make the limitations presented in Section \ref{sec:chp3-ClustGeo-limitations} clearer.
\par
Let $d_0$ be a \textit{covariate} dissimilarity measure measuring dissimilarity between a pair of locations based on the $p$ covariates, and $d_1$ be a \textit{spatial} dissimilarity measure measuring the geographic dissimilarity between a pair of locations. 
Let $\mathbf{D}_0$ and $\mathbf{D}_1$ denote the two corresponding $N \times N$ dissimilarity matrices, where $\mathbf{D}_{0,ij} = (d_{0,ij}) = (d_0(\mathbf{x}_i, \mathbf{x}_j))$ and $\mathbf{D}_{1,ij} = (d_{1,ij})  = (d_1(B_i,B_j))$. 

\par

Ward's covariate and spatial linkage measures used by ClustGeo are defined based on the covariate inertia, $I_0$, and the spatial inertia, $I_1$, which measure the covariate and spatial homogeneity within a cluster respectively. Both expressions are defined for the cluster $C_K^{\alpha}(k)$ as:
\begin{align}
\label{eq:chp3-cov-sp-inertia}
    &I_0(C_{K}^{\alpha}(k)) =\frac{1}{2|C_K^{\alpha}(k)|}\sum_{i \in C_K^{\alpha}(k)}\sum_{j \in C_K^{\alpha}(k)}d^2_{0,ij}, \nonumber \\  
    &I_1(C_K^{\alpha}(k)) = \frac{1}{2|C_K^{\alpha}(k)|}\sum_{i \in C_K^{\alpha}(k)}\sum_{j \in C_K^{\alpha}(k)}d^2_{1,ij}.
\end{align}
Both expressions in Equation \eqref{eq:chp3-cov-sp-inertia} are similar to the cluster sum of squares in Equation \eqref{eq:cluster-ss}, though they have been generalised for use with any covariate and spatial dissimilarity measures. The cluster sum of squares is a special case of $I_0$ if $d_0$ uses Euclidean distance. Smaller values of $I_{0}(C_K^{\alpha}(k))$ indicate that the observations in the cluster, $C_K^{\alpha}(k)$ are more similar in terms of covariates and smaller values of $I_1(C_K^{\alpha}(k))$ indicates that the observations in the cluster $C_K^{\alpha}(k)$ are more similar geographically. The original authors include weights for each observation for both $I_0$ and $I_1$ but these have been omitted here for simplicity. However, their inclusion may be informative in certain circumstances, for instance, the original authors give an example of weighting each location by the inverse of its population. Using $I_0$ and $I_1$, Ward's covariate and spatial linkage can be defined as: 
\begin{align}
\label{eq:chp3-ClustGeo-ward-cov-spa}
\delta_m^{Ward}(C_K^{\alpha}(k), C_K^{\alpha}(l)) = I_m(C_K^{\alpha}(k) \cup C_K^{\alpha}(l)) - I_m(C_K^{\alpha}(k)) - I_m(C_K^{\alpha}(l)), \,\,\,m=0,1.  
\end{align}
Throughout this paper, $\delta_0$ and $\delta_1$ are referred to as the covariate and spatial linkage measures, which for ClustGeo are restricted to be Ward's linkage as indicated by the superscript. ClustGeo combines Ward's covariate and spatial linkage to form a mixed linkage measure which can be expressed as: 
\begin{equation}
\label{eq:chp3-ClustGeo-mixed-linkage}
\delta_{\alpha}^{ClustGeo}(C_K^{\alpha}(k), C_K^{\alpha}(l)) = (1-\alpha) \delta_0^{Ward}(C_K^{\alpha}(k), C_K^{\alpha}(l)) + \alpha \delta_1^{Ward}(C_K^{\alpha}(k), C_K^{\alpha}(l)).
\end{equation}
The mixed linkage measure is a linear combination of $\delta_0^{Ward}$ and $\delta_1^{Ward}$ balanced by a mixing parameter $\alpha \in [0,1]$, where values of $\alpha$ closer to $0$ assign more importance to Ward's covariate linkage measure and $\alpha$ closer to $1$ will assign more importance to Ward's spatial linkage. It is important to note that different choices of $\alpha$ will result in different linkage measures and for each cluster analysis run $\alpha$ is held fixed throughout. 
\par Before applying the clustering algorithm, it is important to rescale the dissimilarity matrices $\mathbf{D}_0$ and $\mathbf{D}_1$ to ensure they have the same order of magnitude. The approach taken by the original authors is to divide each dissimilarity matrix by its maximum value. After the rescaling, the mixed linkage measure, $\delta_{\alpha}^{ClustGeo}$ is calculated and the remainder of the algorithm is carried out in the same way as non-spatial AHC.  
\par To obtain a particular cluster structure one needs to specify values for $K$ and $\alpha$. In practice, one may wish to use a criterion to select the value of $\alpha$, though        the choice of $\alpha$ depends on the number of clusters, $K$. The approach taken by the original authors first selects $K$  using the cluster dendrogram for non-spatial AHC based only on the covariates. Subsequently they plot two criteria considering the proportion of covariate and geographic inertia explained by a clustering and choose an $\alpha$ value that trades off between the two. An alternative approach proposed by \cite{morelli_multidimensional_2025} selects $\alpha$ first, then conditions on $\alpha$ to choose $K$ using a numerical criterion. In this paper, $K$ is chosen based on the epidemiological application and a suitable value of $\alpha$ is identified through a simulation study which considers a range of realistic data scenarios. Therefore, these criteria will not be further discussed here, and one should refer to the original papers if they are of interest.
\par The original authors take the covariate dissimilarity measure $d_0$ to be Euclidean distance which we also use here. However, the algorithm is flexible, so if desired one could use an alternative covariate dissimilarity measure. For the spatial dissimilarity measure $d_1$, for areal data, the original authors propose the neighbourhood dissimilarity measure which can be defined as:
\begin{equation}
\label{eq:chp3-neighbourhood-dissimilarity-measure}
    d_{1}(B_i,B_j) = \mathbb{I}(i \neq j) - w_{ij},
\end{equation}
 where $w_{ij}$ is the entry from row $i$ and column $j$ of the common border neighbourhood matrix, $\mathbf{W}$. For $i \neq j$, the neighbourhood dissimilarity measure can be interpreted as follows:
 \begin{itemize}
     \item If $d_1(B_i, B_j) = 0$, then areas $B_i$ and $B_j$ share a common border meaning the areas are considered similar. 
     \item If $d_1(B_i, B_j) = 1$, then areas $B_i$ and $B_j$ do not share a common border meaning the areas are considered dissimilar. 
 \end{itemize}
Due to its close relationship with the neighbourhood matrix, $\mathbf{W}$, we use the neighbourhood dissimilarity measure in this paper, though again, the flexibility of the algorithm allows for other spatial dissimilarity measures if desired. 
 \par Despite the flexibility of ClustGeo with regards to choice of dissimilarity measure, the impact of Ward's spatial linkage, $\delta_1^{Ward}$, on cluster shape in space was not explored in the original paper and following publications. This motivates the two main novel contributions of this paper which are: 
\begin{enumerate}
    \item Mathematical proof of the inherent morphological biases of the original ClustGeo algorithm towards clumpy spatial clusters.
    \item A new spatial clustering algorithm, GenClustGeo which can be used with a different spatial linkage to be neutral to spatial cluster shape. 
\end{enumerate}

\section{Morphological biasedness inherent to ClustGeo}
\label{sec:chp3-ClustGeo-limitations}
This section presents theoretical results that demonstrate the biasedness of ClustGeo towards clumpy spatial clusters and discusses the implications of this bias in an applied setting. Whilst the main theorems will be presented and discussed here, for brevity, the proofs are omitted and are instead shown in Section 4 of the supplementary material. For ease of presentation, throughout this section $C_K^{\alpha}(k), C_K^{\alpha}(m)$ and $C_K^{\alpha}(l)$ are denoted as $A, B$ and $C$ respectively. 
\par
\begin{figure}[tb] 
\centering 
\begin{subfigure}{0.48\textwidth} 
\centering \includegraphics[width=0.7\linewidth]{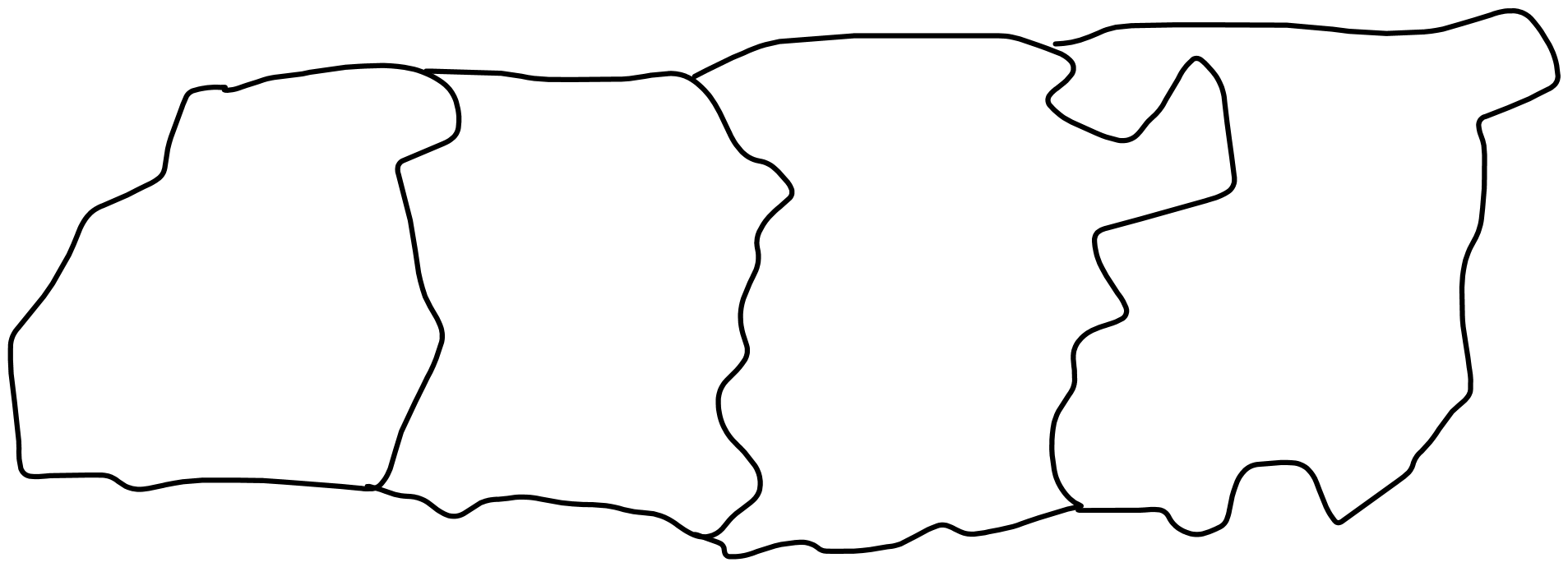} 
\caption{Stringy cluster} 
\label{fig:stringy-example} 
\end{subfigure} 
\hfill 
\begin{subfigure}{0.48\textwidth} 
\centering \includegraphics[width=0.5\linewidth]{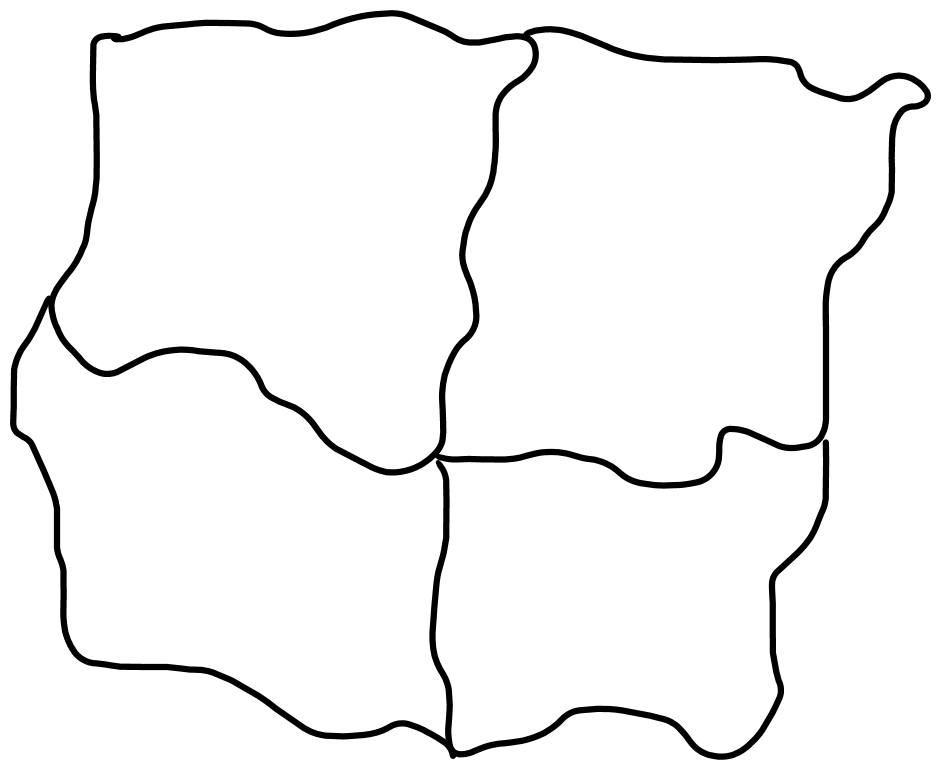} \caption{Clumpy cluster} \label{fig:clumpy-example} \end{subfigure} 
\caption{Examples of stringy and clumpy clusters.} 
\label{fig:stringy-clumpy-example} 
\end{figure}

For areal data, the shape of a spatial cluster is governed by how the areal units within a cluster are connected, with two naturally occurring spatial cluster shapes being stringy and clumpy clusters which are illustrated in Figure \ref{fig:stringy-clumpy-example}.
Mathematically, how stringy or clumpy a cluster is can be determined by the proportion of neighbours within a cluster, which for a cluster $A$ can be expressed as: 
\begin{equation}
\label{eq:prop-neighbours}
\Pneigh{A} = \frac{\Nneigh{A}}{\binom{|A|}{2}}, 
\end{equation}
where $\Nneigh{A} = \frac{1}{2}\sum_{i \in A}\sum_{j \in A}w_{ij}$ counts the \textit{number of neighbours} (areas sharing a border here) within a cluster. Stringy clusters have a lower proportion of neighbours whereas clumpy clusters have a higher proportion of neighbours. For instance, for the stringy cluster in Figure \ref{fig:stringy-example}, the proportion of neighbours is $\frac{1}{2}$ and for the clumpy  
cluster in Figure \ref{fig:clumpy-example} the proportion of neighbours is $\frac{2}{3}$. When $d_1$ is the neighbourhood dissimilarity measure (Equation \ref{eq:chp3-neighbourhood-dissimilarity-measure}), the number of neighbours is directly linked to Ward's spatial linkage, $\delta_1^{Ward}$  through the geographic inertia, $I_1$ (Equation \ref{eq:chp3-cov-sp-inertia}) which can be expressed for a cluster $A$ as:     
$$
 I_1(A) = \frac{1}{|A|}\Nnonneigh{A}, 
$$
 where $\Nnonneigh{A} = \sum_{i \in A}\sum_{j \in A}d_{1,ij} = \binom{|A|}{2} - \Nneigh{A}$, and counts the total \textit{number} of pairs of areas that are \textit{not neighbours}. Holding cluster size constant, clumpy clusters with a higher number of neighbours will have lower values of $I_1$ and stringy clusters with a lower number of neighbours will have higher values of $I_1$. To demonstrate how this impacts Ward's spatial linkage measure, Theorem \ref{theorem:merge-disconnected} below considers the case when three clusters: $A,B$ and $C$ are disconnected in space and shows that when the size or shape of clusters $A$ and $B$ are varied the linkage has a preference over whether cluster $A$ or $B$ is merged with $C$. 
 \begin{theorem}
 \label{theorem:merge-disconnected}
    Let $A$ and $B$ be two clusters that are disconnected from another cluster $C$. If $d_1$ is the neighbourhood dissimilarity measure then the following statements hold: 
    \begin{enumerate}
        \item If $|A| = |B|$ and $\Nnonneigh{A} = \Nnonneigh{B}$, then $\delta_1^{Ward}(A,C) = \delta_1^{Ward}(B,C)$.
        \item If $|A| > |B|$ and $\Nnonneigh{A} = \Nnonneigh{B}$, then $\delta_1^{Ward}(B,C) < \delta_1^{Ward}(A,C)$.
        \item If $|A| = |B|$ and $\Nnonneigh{A} > \Nnonneigh{B}$, then $\delta_1^{Ward}(A,C) < \delta_1^{Ward}(B,C)$. 
        \item If $|A| > |B|$ and $\Nnonneigh{A} < \Nnonneigh{B}$, then $\delta_1^{Ward}(B,C) < \delta_1^{Ward}(A,C)$. 
        \item If $|A| > |B|$ and $\Nnonneigh{A} > \Nnonneigh{B}$, then without further information the size of $\delta_1^{Ward}(A,B)$ relative to $\delta_1^{Ward}(B,C)$ is undetermined. 
    \end{enumerate}
\end{theorem}
\noindent
For case 1 in Theorem \ref{theorem:merge-disconnected}, Ward's spatial linkage does not have a preference for whether clusters $A$ or $B$ is merged with $C$. For case 2-4 Ward's spatial linkage does have a preference which depends on either the size or shape of the clusters being merged. For case 5, without further information we cannot determine if the algorithm would prefer to merge cluster $A$ or $B$ with $C$. To demonstrate the consequences of this theorem in an applied setting, for each of the cases, example illustrations are shown in Figure \ref{fig:example-cases} with relevant calculations shown in Section 4 of the supplementary material.  
\begin{figure}[tb] 
\centering 
\begin{subfigure}{0.48\textwidth} 
\centering 
\includegraphics[width=0.8\linewidth]{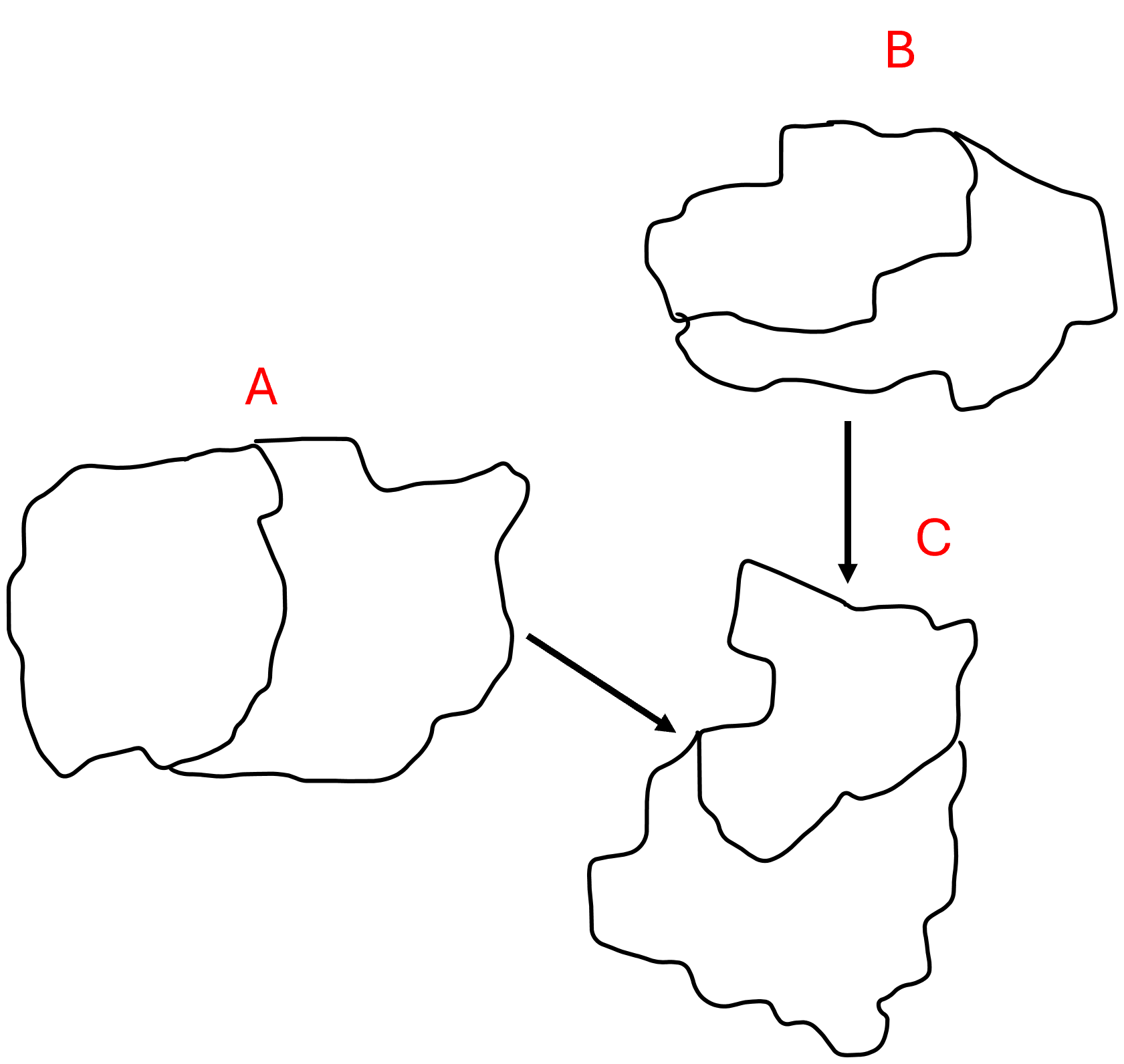} 
\caption{Case 1} 
\label{fig:case1-ex} 
\end{subfigure} 
\hfill 
\begin{subfigure}{0.48\textwidth} 
\centering 
\includegraphics[width=0.8\linewidth]{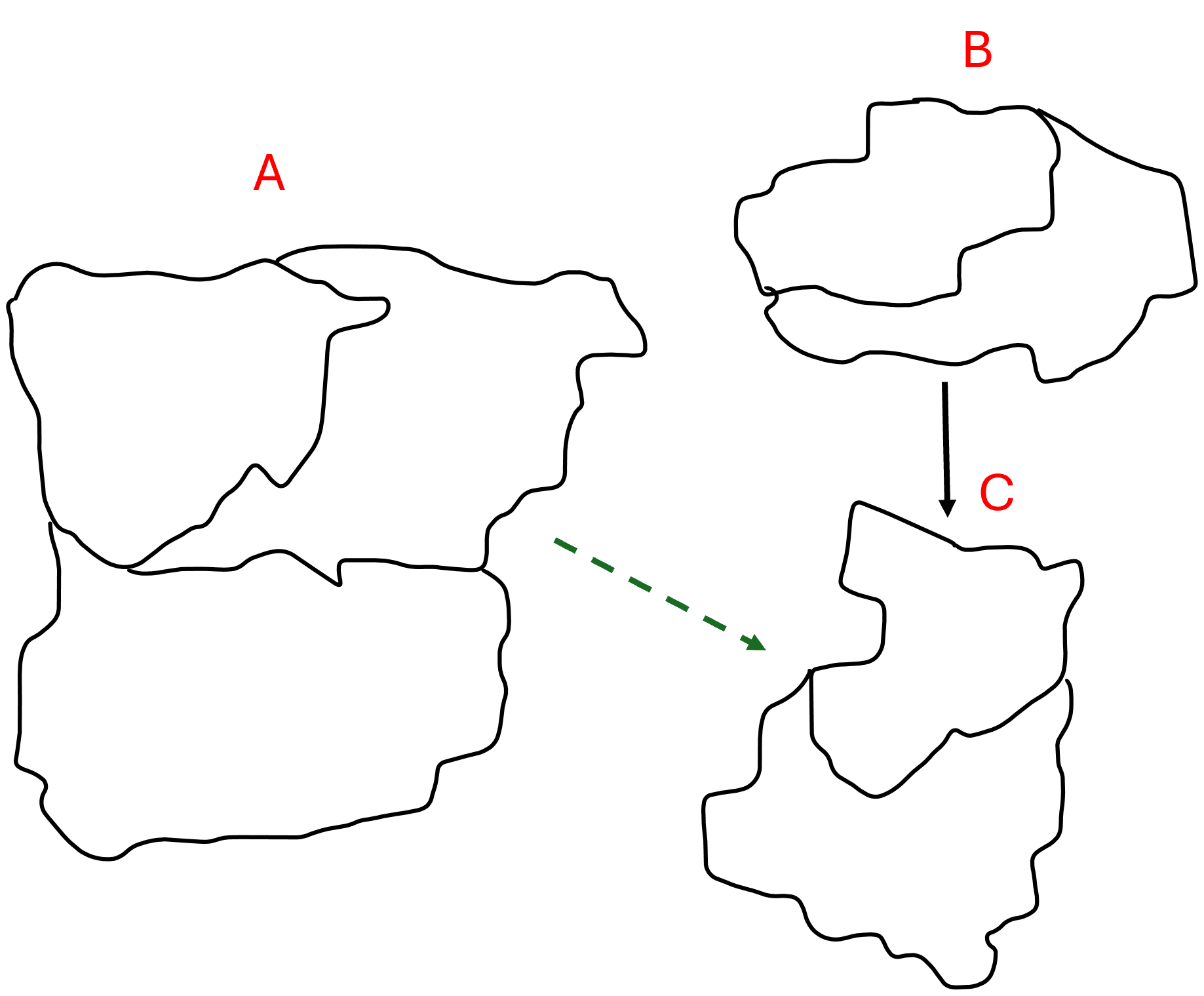} 
\caption{Case 2} 
\label{fig:case2-ex} 
\end{subfigure} 
\vspace{0.5em}
\begin{subfigure}{0.48\textwidth} 
\centering 
\includegraphics[width=\linewidth]{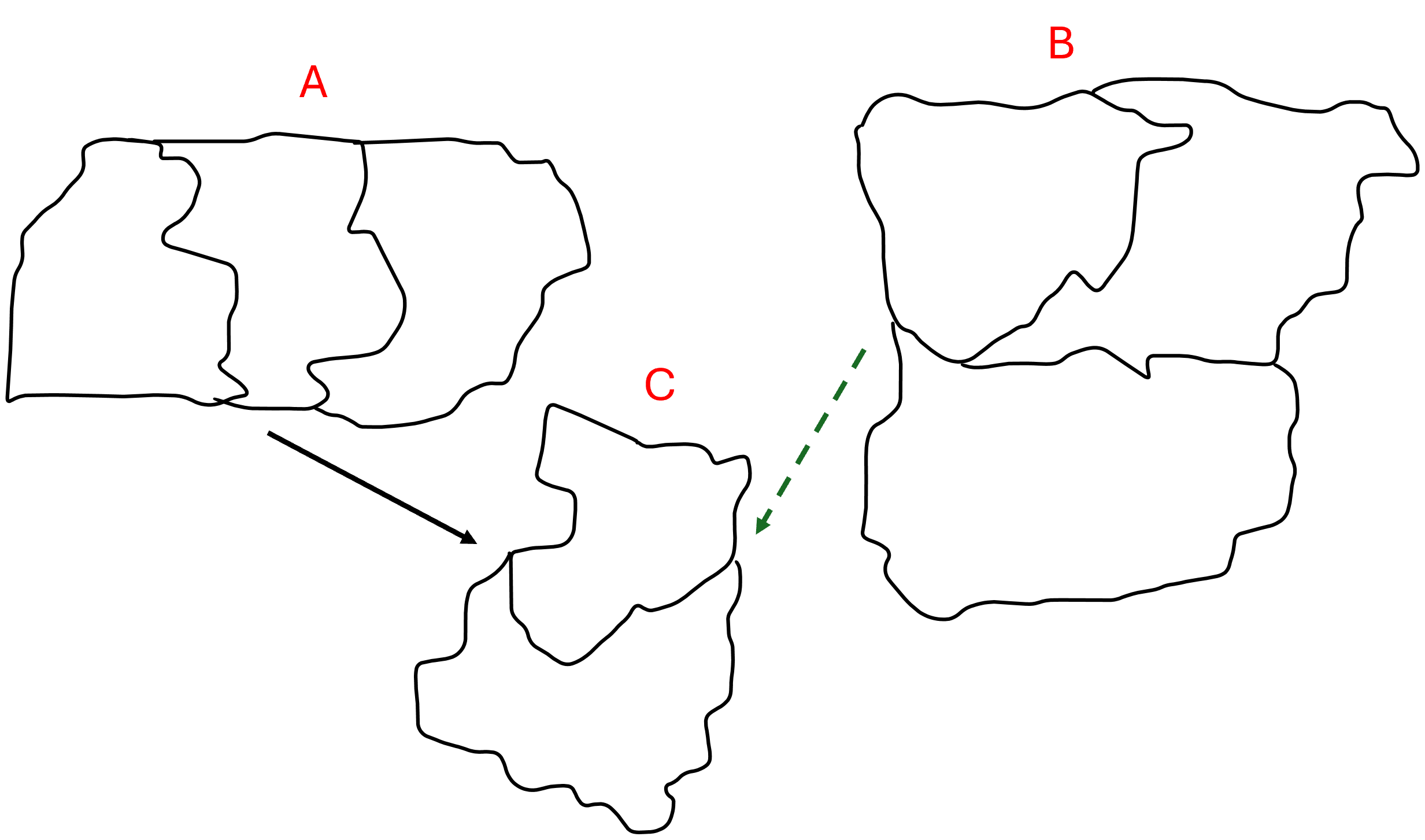} 
\caption{Case 3} 
\label{fig:case3-ex} 
\end{subfigure} 
\hfill 
\begin{subfigure}{0.48\textwidth} 
\centering 
\includegraphics[width=\linewidth]{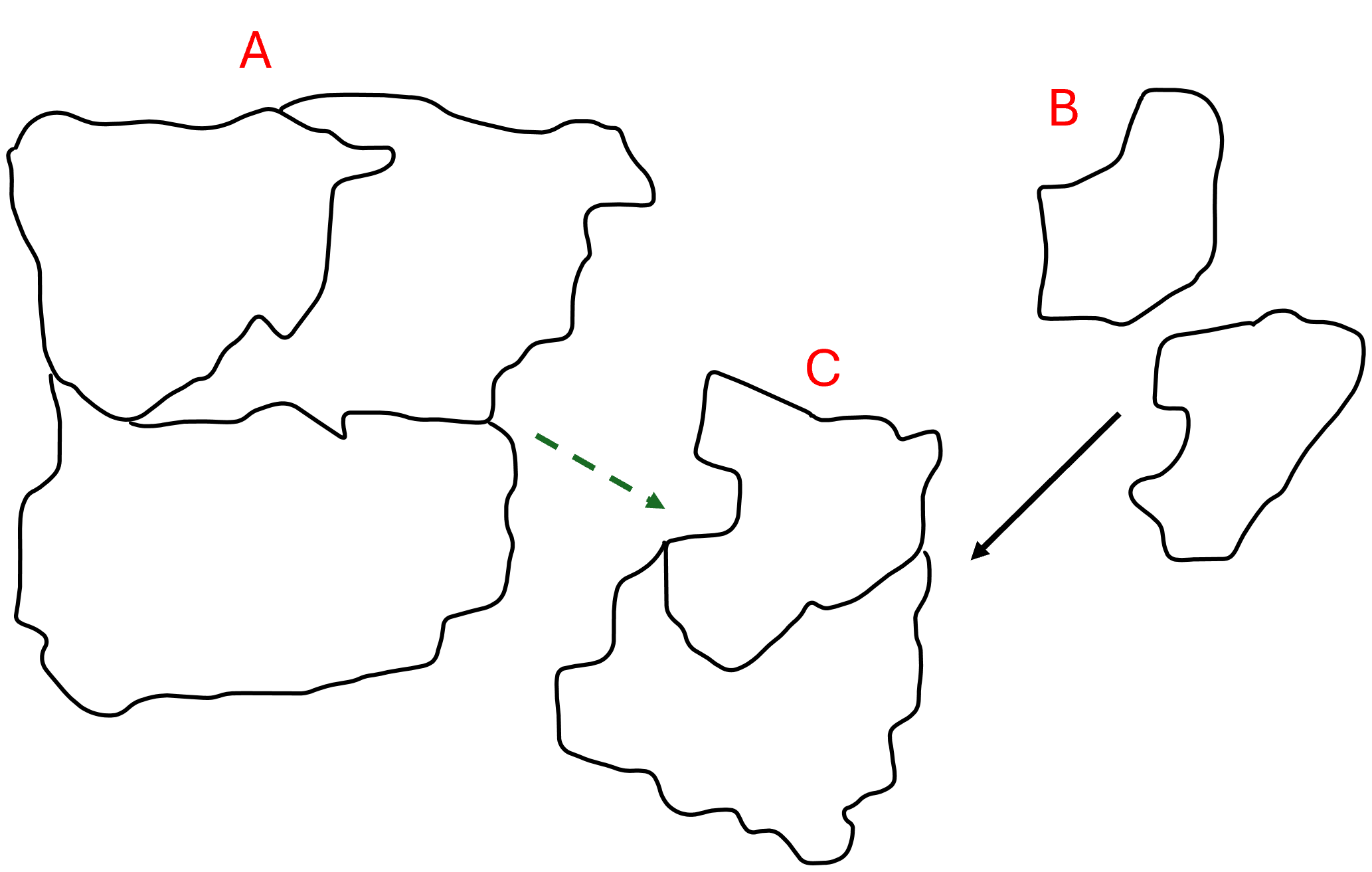} 
\caption{Case 4} 
\label{fig:case4-ex} 
\end{subfigure} 
\caption{Example illustrations of clusters $A$, $B$ and $C$ for cases 1-4 in Theorem \ref{theorem:merge-disconnected}. As indicated by the arrows, in each instance the merging of clusters $A$ or $B$ with $C$ is being compared, with the solid arrow indicating the preferred merge.} 
\label{fig:example-cases} 
\end{figure}
\noindent
An interpretation for each of the illustrations is given below:
\begin{itemize}
    \item For the case 1 illustration, clusters $A$ and $B$ both have the same size and shape meaning that there is no structural difference between the clusters, so it makes sense that Ward's spatial linkage has no preference over whether cluster $A$ or $B$ is merged with $C$. 
    \item For the case 2 illustration, all areas in clusters $A$ and $B$ share a border with each other, however, cluster $A$ is larger than cluster $B$. Consequently, Ward's spatial linkage prefers to merge clusters $B$ and $C$, so it appears the linkage prefers to preserve larger clumpy clusters. 
    \item For the case 3 illustration, cluster size is held constant but cluster $A$ is stringy whereas cluster $B$ is clumpy. Ward's spatial linkage prefers to merge clusters $A$ and $C$ which indicates the linkage is preserving clumpy clusters. 
    \item It was difficult to illustrate case 4 for spatially contiguous clusters, hence, cluster $B$ is disconnected which is allowed under ClustGeo because it does not enforce spatial contiguity. Ward's spatial linkage prefers to merge the smaller disconnected cluster $B$ with $C$, yet another indication the linkage has a preference to preserve large clumpy clusters.  
\end{itemize}
Interestingly, for case 4, the merging of $B$ and $C$ would result in 3 disconnected components, whereas the merging of $A$ and $C$ only results in 2. Therefore, it appears that in some instances, the preferences of Ward's spatial linkage towards large clumpy clusters is in conflict with the formation of spatially contiguous clusters, clearly an undesirable property. Due to the nature of AHC the examples shown in Figure \ref{fig:example-cases} could realistically occur in the initial merges of the algorithm. Consequently, if an incorrect merge is made at an early stage due to the preferences of a spatial linkage measure, this can impact the final clustering. We now present Theorem \ref{theorem:merge-connected} that shows when cluster shape and size are held constant for two clusters $A$ and $B$ that are connected to another cluster $C$, Ward's spatial linkage is biased towards clumpy clusters.   
\begin{theorem}
\label{theorem:merge-connected}
Suppose that $d_1$ is the neighbourhood dissimilarity measure and $\delta_1^{Ward}$ is Ward's spatial linkage measure. Let $A, B$ and $C$ be clusters such that: $|A| = |B|$, $\Nnonneigh{A} = \Nnonneigh{B}$, 
and $\Nmergenonneigh{A}{C} > \Nmergenonneigh{B}{C}$. It then follows that $\delta_1^{Ward}(B,C) < \delta_1^{Ward}(A,C)$.
\end{theorem}
\noindent 
The function $\Nmergenonneigh{A}{C} = \frac{1}{2}\sum_{i \in A}\sum_{j \in C}d_{1,ij}$ counts the total pairs of areas between cluster $A$ and $C$ that are not neighbours, which holding current cluster size and shape constant gives an indication of how clumpy the cluster $A \cup C$ would be. Theorem \ref{theorem:merge-connected} implies that holding covariates constant, Ward's spatial linkage prefers to merge $B$ and $C$, thus indicating a bias towards clumpy clusters. 

\par 

Given these results, it should be clear that Ward's spatial linkage will always tend to bias towards clumpy clusters. As mentioned before, for specific applications of spatial clustering such as disease mapping, this is not always reasonable. \cite{mclafferty_disease_2015} highlights that irregularly shaped clusters may reflect ``\textit{uneven environmental and settlement patterns}". For disease mapping, this may mean that disease risk between groups of areas on each side of the physical boundary will differ, potentially resulting in a stringy cluster. This motivates the need for our generalisation of ClustGeo, GenClustGeo, which has the flexibility to handle irregularly shaped spatial clusters.  

\section{GenClustGeo}
\label{sec:chp3-GenClustGeo}
In this section we propose GenClustGeo, a novel generalisation of the ClustGeo algorithm, that in combination with a new spatial linkage addresses the morphological biasedness discussed in the previous section. GenClustGeo generalises ClustGeo by relaxing the assumption of using Ward's linkage for the covariate and spatial linkage measures and instead allows the user to specify their own covariate and spatial linkage measure. Like ClustGeo, the covariate and spatial linkages are balanced by a mixing parameter $\alpha$ controlling the importance given to space. 
\subsection{Proposed clustering algorithm}
Like ClustGeo, GenClustGeo uses a covariate dissimilarity measure, $d_0$ and a spatial dissimilarity measure, $d_1$ for measuring dissimilarity between observations. For measuring cluster dissimilarity, GenClustGeo uses a novel general mixed linkage measure which is defined for clusters $C_K^{\alpha}(k)$ and $C_K^{\alpha}(l)$ as:
\begin{equation}
    \label{eq:general-mixed-linkage}
    \delta_{\alpha}(C_K^{\alpha}(k), C_K^{\alpha}(l)) = (1-\alpha)\delta_0(C_K^{\alpha}(k),C_K^{\alpha}(l))  + \alpha \delta_1(C_K^{\alpha}(k), C_K^{\alpha}(l)).
\end{equation}
This new general mixed linkage measure differs from the mixed linkage (Equation \ref{eq:chp3-ClustGeo-mixed-linkage}) used by ClustGeo because now rather than being restricted to Ward's linkage, $\delta_0$ can be any covariate linkage measure and $\delta_1$ can be any spatial linkage measure . The mixing parameter $\alpha \in [0,1]$ has a similar interpretation to the original ClustGeo algorithm with higher values of $\alpha$ give more importance to the spatial linkage measure. Smaller values of $\delta_{\alpha}(C_K^{\alpha}(k),C_K^{\alpha}(l))$ for $\alpha \in (0,1)$ indicate that the observations in clusters $C_K^{\alpha}(k)$ and $C_K^{\alpha}(l)$ are more similar to each other, both in terms of covariates and space. Like the original ClustGeo, the covariate and spatial dissimilarity matrices are rescaled by dividing $\mathbf{D}_0$ and $\mathbf{D}_1$ respectively by their maximum observation. We propose the number of non-contiguous clusters $K$, is selected in the same way as ClustGeo by inspection of the non-spatial cluster dendrogram which is illustrated on the motivating data in Section 7 of the supplementary material. To obtain the spatially contiguous cluster labels, the non-contiguous cluster labels can be post-processed as outlined in Section \ref{sec:notation}. To decide on selection of
the mixing parameter $\alpha$, we perform a simulation study which considers a range of realistic data scenarios, for a choice of covariate and spatial linkage measure that we believe are suitable for the motivating data. 
\par
In terms of covariate and spatial linkage measures, if  $\delta_0 = \delta_0^{Ward}$ and $\delta_1 = \delta_1^{Ward}$ then $\delta_{\alpha} = \delta_{\alpha}^{ClustGeo}$, demonstrating that ClustGeo is a special case of GenClustGeo. However, as previously stated, the user  is not restricted to using Ward's linkage for the covariate and spatial linkage measure. For the covariate linkage measure, the user can choose any standard linkage measure, for example, single, complete or average linkage. For the simulation study and motivating application we use Ward's covariate linkage because it is widely used for AHC  \citep{randriamihamison_applicability_2021}. In order to fix the morphological biasesdness of the original ClustGeo, in the next section we propose a new connectedness spatial linkage measure. Therefore, using the same covariate linkage measure for ClustGeo and GenClustGeo allows for a fair comparison of the spatial linkage measures in the simulation study and on the motivating data. Code to implement the GenClustGeo algorithm in \code{R} \citep{r_core_team_r_2026} along with helper functions and example data is available on GitHub which can be accessed at \url{https://github.com/mattjparker/GenClustGeo}.
\subsection{Proposed connectedness linkage measure} 
\label{sec:chp3-spat-linkage-measures}
The spatial linkage measure, $\delta_1$, is a measure of how close together the clusters are geographically. The original ClustGeo algorithm uses Ward's linkage as a spatial linkage measure which we proved was morphologically biased towards clumpy clusters. The flexibility of GenClustGeo allows for the use of any standard linkage as a spatial linkage measure. For areal unit data, in many applied settings, one may not have prior beliefs regarding the shape of spatial clusters. Thus, we define a new connectedness spatial linkage measure, which is neutral towards spatial cluster shape and can be written for clusters $C_K^{\alpha}(k)$ and $C_K^{\alpha}(l)$ as:
    \begin{equation}
    \label{eq:chp3-connectedness-linkage}
        \delta_1^{conn}(C_K^{\alpha}(k),C_K^{\alpha}(l)) = \begin{cases}
        1 & \text{if clusters $C_K^{\alpha}(k)$ and $C_K^{\alpha}(l)$ are not spatially connected}, \\
        0 & \text{otherwise}.
    \end{cases}
    \end{equation}
The term spatially connected means that clusters $C_K^{\alpha}(k)$ and $C_K^{\alpha}(l)$ contain at least one pair of areas that share a common border between the two (i.e. $\max_{i\in C_K^{\alpha}(k), j \in C_K^{\alpha}(l)}w_{ij} = 1$). The connectedness linkage measure was motivated by the Anderson spatially constrained algorithm \citep{anderson_identifying_2014} which merges only spatially connected clusters using a similar criterion. 
\par
The advantage of GenClustGeo with the connectedness linkage measure over the original ClustGeo algorithm is its neutrality towards spatial cluster shape. For the cases in Theorem \ref{theorem:merge-disconnected} the connectedness linkage measure would apply an equal penalty of 1 in all cases, and for the case in Theorem \ref{theorem:merge-connected} it does not have a preference towards which connected cluster is merged and instead lets the covariate data decide. In contrast, ClustGeo had preferences over which disconnected clusters are merged when the size and shape of cluster varied and prefers to form a clumpy cluster in the connected case. The connectedness linkage measure is also equivalent to single linkage when $d_1$ is the neighbourhood dissimilarity measure. This can be shown by writing the value of single linkage for clusters $C_K^{\alpha}(k)$ and $C_K^{\alpha}(l)$ as:
    $$
     \min_{i \in C_K^{\alpha}(k), j \in C_K^{\alpha}(l)}d_{1,ij}.
    $$
The expression will be 0 if  clusters $C_K^{\alpha}(k)$ and $C_K^{\alpha}(l)$ contain at least one pair of areas that share a common border and 1  otherwise, which is equivelant to the condition in Equation \eqref{eq:chp3-connectedness-linkage}. In theory, this allows our linkage measure to be extended to different choices of $d_1$. As discussed in Section \ref{sec:chp3-reveiw-methods}, single linkage can be undesirable for covariate data due to producing elongated covariate clusters, however, we argue the connectedness linkage measure is a sensible choice of spatial linkage measure for areal data  because it treats all shapes of spatial cluster equally. 

\section{Simulation study}
\label{sec:chp3-simulation-study}
In this section we present a series of simulation studies to compare the performance of non-spatial agglomerative hierarchical clustering (denoted NSAHC) against three spatially constrained extensions, namely the Anderson spatially constrained AHC (ASCAHC), ClustGeo and GenClustGeo algorithms. The main study is presented below, while additional results are presented in Section 6 of the supplementary material.

\subsection{Data generation}
\label{sec:chp3-data-generation}
The study is based on the $N  = 786$ Data Zones (DZ's) from the city of Glasgow used in the motivating study, and disease risk surfaces are generated with $K=3$ distinct levels corresponding to low, average, and high risk areas. Based on these 3 levels we generated two true cluster structure templates, each containing $K_c = 25$ spatially contiguous clusters. The first template mainly comprises small stringy  high-risk and low-risk clusters, which are combined with a large clumpy average risk cluster. It is displayed in Figure \ref{fig:simulation-template}, and the results from this template are presented below. The second template comprises all clumpy clusters, and its spatial pattern is presented in Section 6.1 of the supplementary material. 

\par

To numerically quantify the differences in the cluster shapes between our two cluster templates we compute the average proportion of neighbours for a clustering $\mathcal{P}_{K_c}$ via
    $$
    \overline{\Pneigh{\mathcal{P}_{K_c}}} =\frac{1}{K_c}\sum_{k = 1}^{K_c}\Pneigh{C_{K_c}(k)},
    $$
where $\Pneigh{C_{K_c}(k)}$ denotes the proportion of neighbours in cluster $C_{K_c}(k)$ which was defined in Equation \eqref{eq:prop-neighbours}. Excluding the large average risk cluster and singletons from the above calculation yields $\overline{P_N} = 0.32$ for the stringy template and $\overline{P_{N}} = 0.41$ for the clumpy template, indicating that on average the non-singleton low and high risk spatially contiguous clusters in the clumpy template have a higher proportion of shared borders and thus are clumpier. 

\par

Collectively, these two simulation designs allow us to examine whether the morphological biases inherent in ClustGeo result in poorer cluster identification in the presence of stringy clusters, while also assessing the potential loss in performance from our more neutral GenClustGeo algorithm in the presence of clumpy clusters.

\begin{figure}[tb]
\centering
\includegraphics[width=0.7\linewidth]{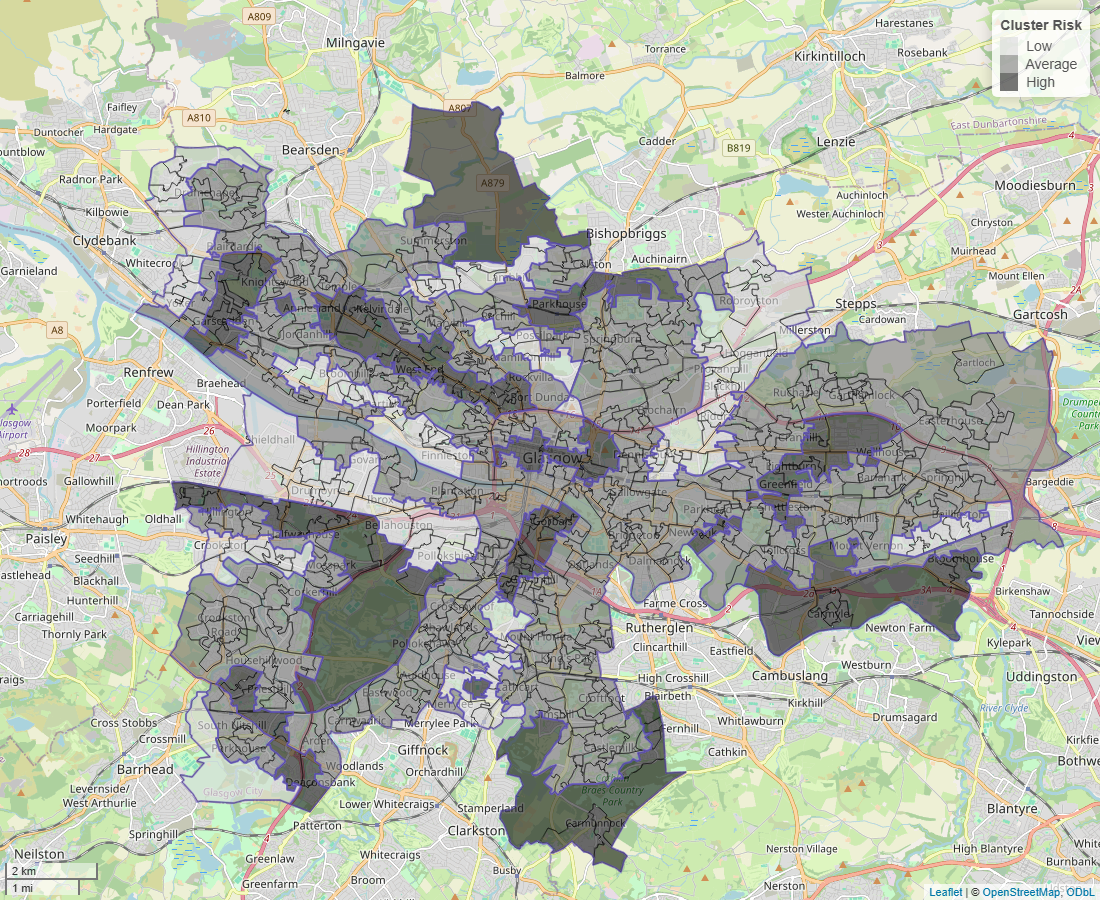}
\caption{True cluster structure containing mainly stringy spatial clusters. The cluster boundaries are highlighted with a blue border, while the shading denotes whether the cluster is low, average or high risk.}
\label{fig:simulation-template}
\end{figure}

\par

Each simulated data set comprises observed and expected disease counts $\{Y_i, e_i\}$, and the quantity to be clustered in each case is the log SPR given by $\ln(\text{SPR})=\ln\left( {Y_{i}}/{e_{i}} \right)$. The observed disease counts are generated independently from Poisson distributions with means $e_{i}\theta_{i}$, where $\theta_i$ denotes the true disease risk in area $i$. The size of the expected counts $\{e_i\}$ are varied in the study design to examine the impact of disease prevalence on clustering performance, and their specification is described below. The vector of true disease risks $ \boldsymbol{\theta} = (\theta_{1,}, \cdots, \theta_{N})$ are generated on the natural log scale from a multivariate normal distribution,  with mean $\boldsymbol{\mu}_{\lambda}$ for clustering and a spatially smooth covariance matrix $\tau^2\mathbf{V}$. The correlation matrix $\mathbf{V}$ is represented by an exponential autocorrelation function based on pairwise Euclidean distances between the DZ centroids, and the spatial range parameter is chosen so that the spatial correlation at the 5th percentile of pairwise distances is $0.95$. The mean $\boldsymbol{\mu}_{\lambda}$ is piecewise constant with values $(-\lambda, 0, \lambda)$, which are respectively assigned to DZs in the low, average and high risk clusters. Thus, the separation of clusters and hence the ease in which they can be identified is determined by $(\lambda, \tau^2)$, with larger values of $\lambda$ and smaller values of $\tau^2$ leading to more well separated clusters (larger differences in their log SPR) that are easier to identify.

\subsection{Study design}
Nine separate scenarios are considered in this study, which include all pairwise combinations of the following two factors. 

\begin{itemize}
    \item \textbf{Disease prevalence} - Three disease prevalences are considered by generating the expected counts $\{e_i\}$ as follows: (i) Common - $e_{i} \sim \text{Uniform}(50,150)$; \\ (ii) Moderate - $e_{i} \sim \text{Uniform}(30,50)$; and (iii) Rare - $e_{i} \sim \text{Uniform}(5,15)$.  Based on the Poisson model $Y_i\sim\mbox{Poisson}(e_i\theta_i)$ and using the delta method approximation, the variance of the log SPR is given by $\ 1/ (e_i\theta_i)$. Thus, the more prevalent the disease is the less noise there is in the observed data.

    \item \textbf{Cluster separation} - The ease of cluster identification depends on $(\lambda, \tau^2)$, and here we consider the following three combinations: (i) Easy separation - $\tau^2 = 0.1$ and $\lambda = 1$; (ii) Medium separation - $\tau^2 = 0.25$ and $\lambda = 0.75$; and (iii) Hard separation - $\tau^2 = 0.25$ and $\lambda = 0.5$.
\end{itemize}

One hundred simulated datasets are generated under each of the nine scenarios, and the four clustering algorithms are applied in each case. The GenClustGeo algorithm proposed here uses Ward's covariate linkage and the connectedness spatial linkage  (see \ref{eq:chp3-connectedness-linkage}), so to ensure a fair comparison the other three algorithms also use Ward's linkage when measuring covariate dissimilarity. The NSAHC, ClustGeo and GenClustGeo algorithms are provided with the true number of non-contiguous clusters $K=3$, and an additional post processing step is carried out to obtain the number of spatially contiguous clusters. In contrast, ASCAHC is provided with the true number of spatially contiguous clusters $K_c = 25$, because it does not require the number of non-spatial risk levels to  be specified.  Finally, the ClustGeo and GenClustGeo algorithms utilise a mixing parameter $\alpha$, which in this study is fixed at 0.1 because a second simulation study presented in Section 6.2 of the supplementary material found it was optimal in almost all scenarios. 

\par

The performance of the algorithms is compared using the adjusted rand Index (ARI) \citep{hubert_comparing_1985}, which for each algorithm quantifies the agreement between the true and estimated spatially contiguous cluster structures. The ARI yields values between $[-1, 1]$, where a value of 1 represents complete agreement between the two structures, a value of 0 corresponds to an agreement arising from the random assignment of points to clusters, while a value close to minus 1 corresponds to much worse agreement than would be obtained by a random assignment (discordant). Additionally, we also measure the total number of spatially contiguous clusters estimated by each algorithm, and compare it to the true number $K_c=25$ to see if each method is identifying too many or too few clusters overall. Note, by construction the ASCAHC algorithm is forced to find 25 clusters, so this metric is not relevant here.

\subsection{Results  for the first template (with stringy clusters)}
\label{sec:chp3-simulations-comparison-methods}
\begin{figure}[h]
\centering
\begin{subfigure}[b]{0.95\textwidth}
\centering
\includegraphics[width=\linewidth]{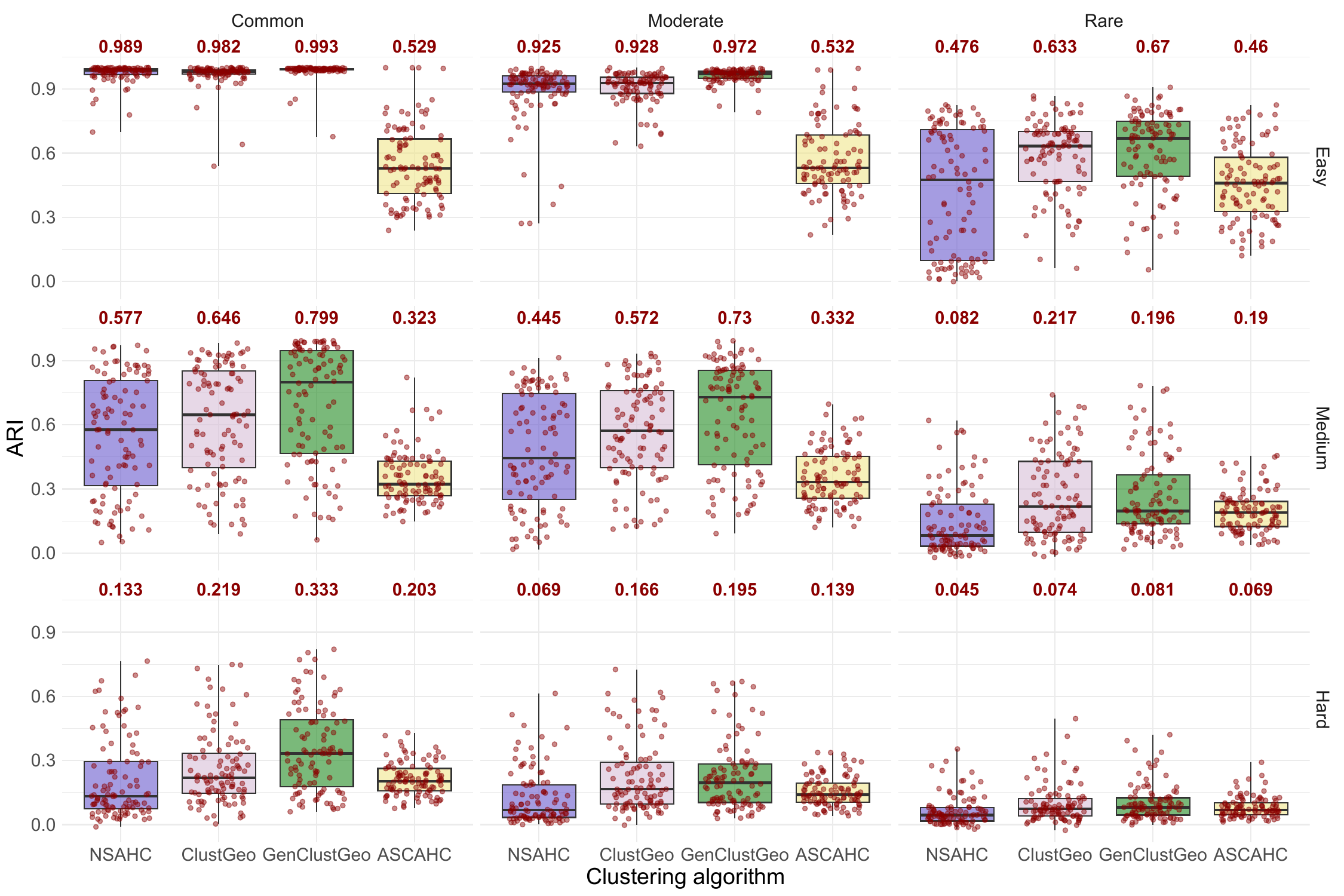}
\caption{Adjusted Rand Index}
\label{fig:chp3-simulations-ARI-stringy}
\end{subfigure}
\hfill
\begin{subfigure}[b]{0.95\textwidth}
\centering
\includegraphics[width=\linewidth]{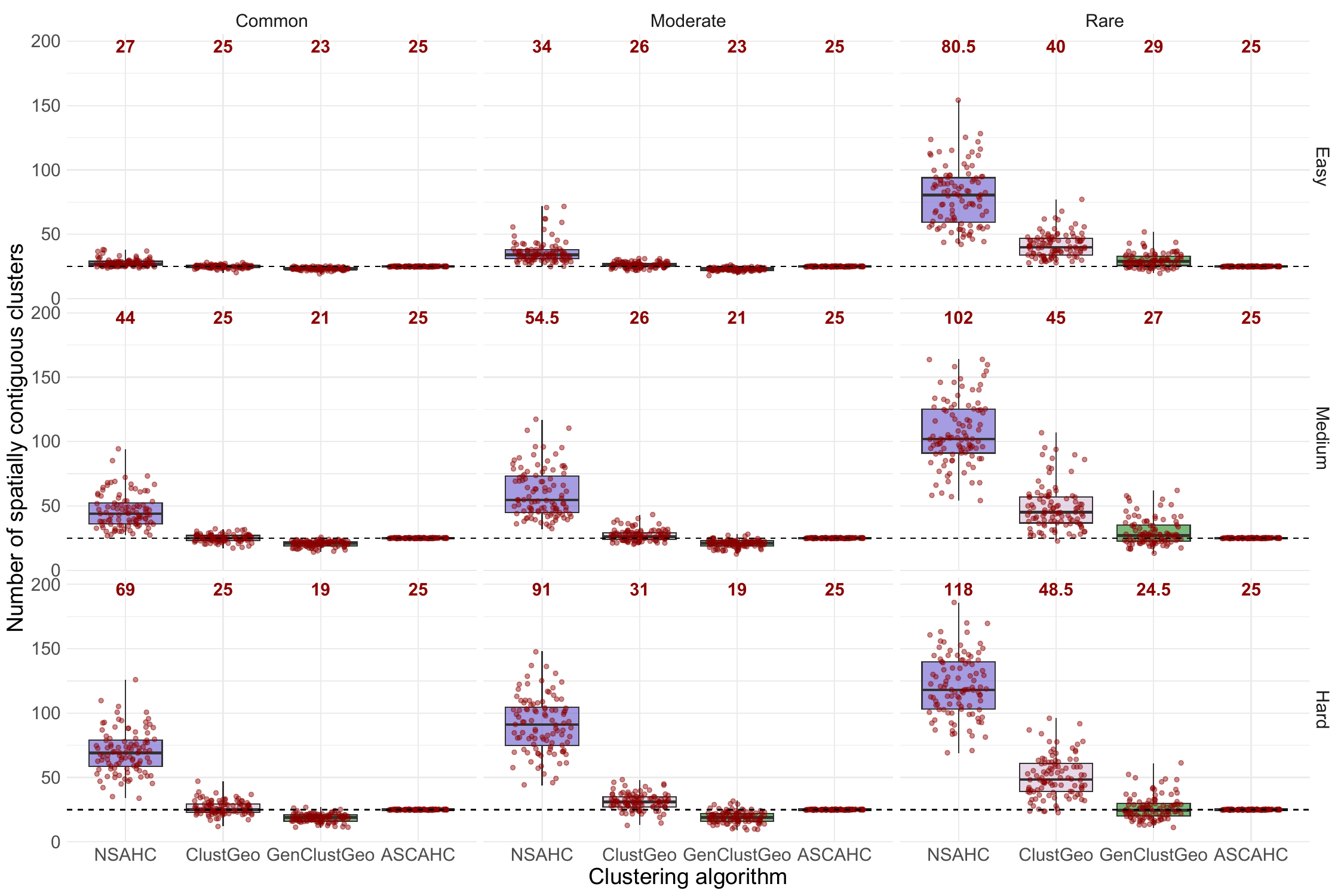}
\caption{Number of spatially contiguous clusters}
\label{fig:chp3-simulations-Kc-stringy}
\end{subfigure}
\caption{Boxplots presenting the results from the 9 scenarios for the four clustering algorithms (NSAHC, ClustGeo, GenClustGeo and ASCAHC), where the columns relate to different disease prevalences while the rows relate to different cluster separability. Panel (a) displays the adjusted Rand index while panel (b) shows the number of spatially contiguous clusters identified. The median ARI and number of spatially contiguous clusters are given in red above each plot. The horizontal dashed line in panel (b) is the true number of clusters at $K_c = 25$.}
\label{fig:chp3-simulations-ARI-kc-stringy}
\end{figure}

The results of the study  are presented in Figure \ref{fig:chp3-simulations-ARI-kc-stringy}, where Panel (a) displays the adjusted Rand index (ARI) while panel (b) shows the number of spatially contiguous clusters identified. Each panel presents the results from the 9 scenarios, where the columns relate to different disease prevalences while the rows relate to different levels of cluster separability. Each sub-plot displays boxplots of the relevant metrics obtained from the four clustering algorithms, where the individual points are superimposed for clarity. Finally, the numbers above each plot give the median values across the 100 simulated data sets. The level of difficulty in the clustering increases as you move from top to bottom and from left to right across the 9 sub-plots, because the easiest case is of a common disease (low noise) and easy cluster separation, while the hardest case is for a rare disease (high noise) with hard cluster separation. 

\par
Panel (a) shows that in the easiest scenario (top left sub-plot) the NSAHC, ClustGeo and GenClustGeo algorithms all perform well with ARI values close to one, while surprisingly the ASCAHC algorithm performs very poorly. An inspection of the latter results reveals that ASCAHC tends to split the large average risk cluster into multiple smaller clusters, so even though the algorithm typically recovers the true low and high risk clusters its ARI is still drastically reduced. As the difficulty of the clustering challenge increases (move from top left to bottom right in the Figure) all models perform worse in terms of ARI, which is to be expected as the clusters have less separation between them and the observed data has larger levels of random noise. For example, for the hard separation of groups with a rare disease GenClustGeo has the highest median ARI of the four methods at only 0.081. In general, the figure shows that our GenClustGeo algorithm consistently performs the best across the range of scenarios considered, having the highest median ARI in 8 of the 9 scenarios. For example, for the medium separation of groups with a moderate disease, NSAHC, ClustGeo and ASCAHC have median ARIs of 0.455, 0.572 and 0.332 respectively while GenClustGeo has a median value of 0.73, a substantial improvement of the latter.
 
\par

Focusing on panel (b), the non-spatial AHC algorithm massively overestimates the number of spatially contiguous clusters in the data, which becomes more extreme the harder the clustering challenge is. In the easy case of a common disease with easy separation it estimates 27 clusters on average (truth is $K_c = 25$), which rises to 118 in the hardest of the nine scenarios. The addition of spatial smoothing constraints into the clustering algorithm dramatically reduces this problem, as the corresponding median number of clusters range between 25 and 48.5 for ClustGeo and between 19 and 29 for GenClustGeo. The latter thus exhibits a slight underestimation in the number of spatially contiguous clusters on average, and an inspection of the results for individual data sets suggests that this is because the algorithm is failing to  identify a small number of singleton clusters. 

\par

\subsection{Results  for the second template (with clumpy clusters)} The corresponding results from the clumpy template are presented in Section 6.3 of the supplementary material, which shows that ClustGeo and GenClutgeo generally perform similarly even though the simulation design is biased towards ClustGeo given its true cluster shapes. Taken together with the results presented here, it seems that our morphologically more neutral GenClustGeo algorithm is the most appropriate spatial adaptation of AHC out of those considered in this study.

\section{Results - the risk of self-reported poor health in Glasgow}
\label{sec:chp3-real-data-analysis}
Both the ClustGeo and GenClustGeo algorithms were applied to the self-reported poor health data described in Section \ref{sec:chp3-motivating-data}. The aim is to identify clusters of Data Zones that exhibit the highest risks of poor health to allow policymakers to target their scarce health resources where they are most needed. We cluster the standardised prevalence ratio (SPR), which measures the risk of poor health in each Data Zone relative to the average rate of poor health across Scotland. From a public health perspective, it is reasonable to apply the algorithms with $K=3$ risk levels, corresponding to clusters with a low, average, and high risk of poor health across the city.  However, the exploratory analysis of these data presented in Section 2 of the supplementary material shows that, for Glasgow, a likely interpretation of  these three risk levels  is below average, slightly above average, and very high. As a further justification for the validity of using $K=3$ risk levels, we constructed a dendrogram from a non-spatial AHC algorithm  using Ward's linkage, and the results are presented in Section 7 of the supplementary material.

\begin{figure}[h]
    \centering
    \begin{subfigure}{0.8\textwidth}
        \centering
        \includegraphics[width=\linewidth]{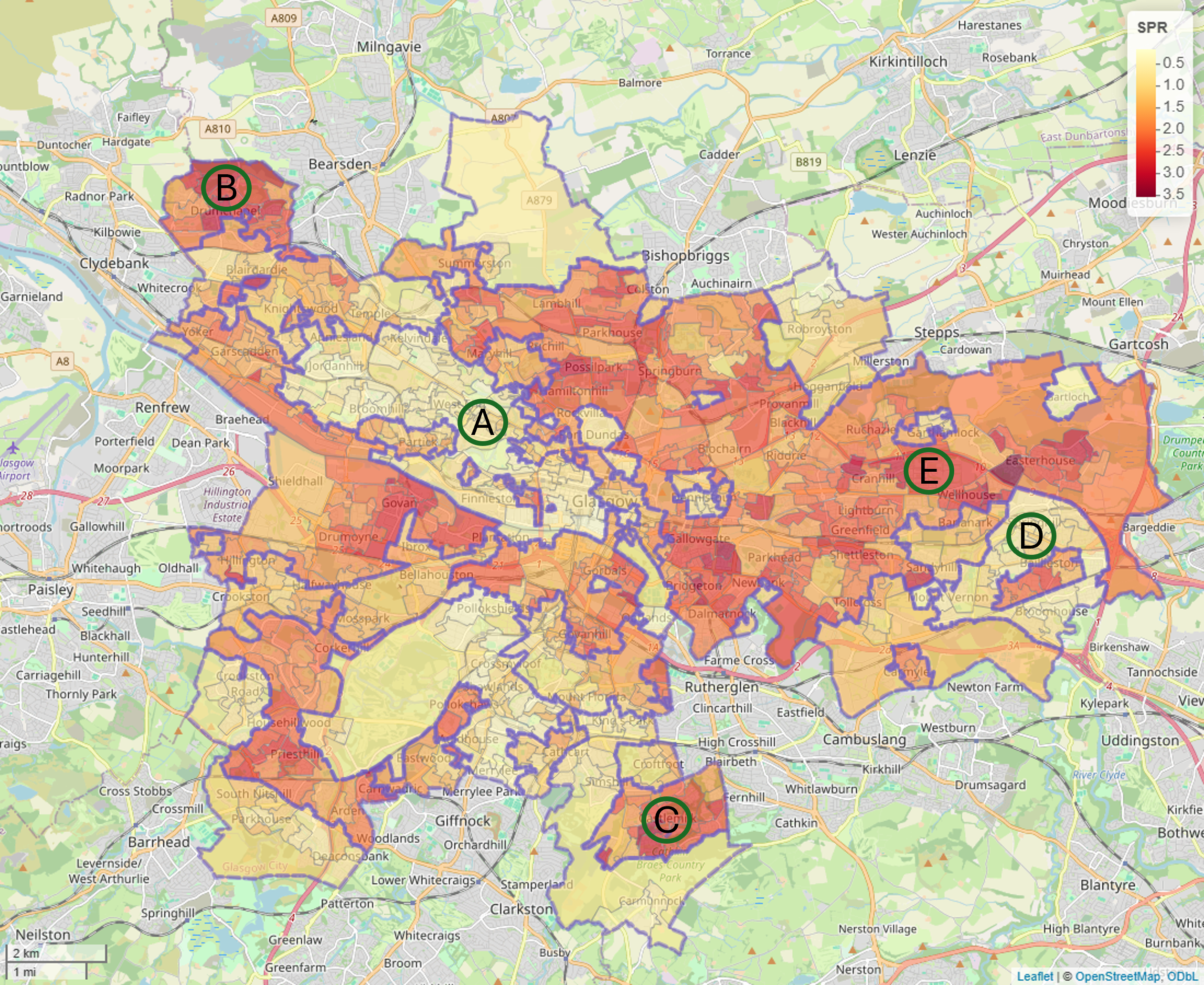}
        \caption{ClustGeo ($\alpha = 0.1$)}
        \label{fig:analysis-ClustGeo-map-0.1}
    \end{subfigure}
   \vspace{1em}   
    \begin{subfigure}{0.8\textwidth}
        \centering
        \includegraphics[width=\linewidth]{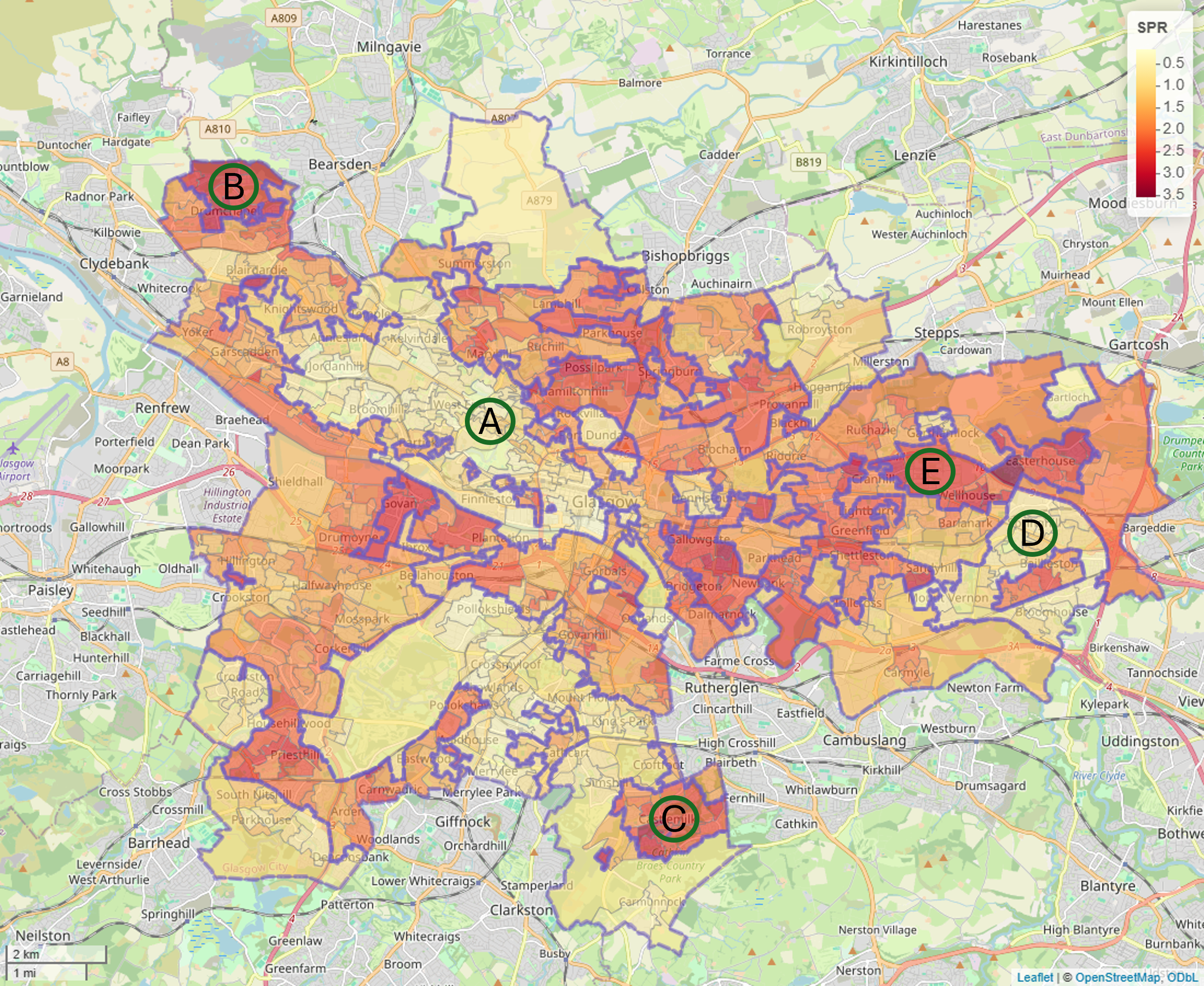}
        \caption{GenClustGeo  ($\alpha = 0.1$)}
        \label{fig:analysis-GenClustGeo-map-0.1}
    \end{subfigure}
\caption{Maps of the SPRs of self-reported poor health for Data Zones across Glasgow. The spatially contiguous clusters identified by the ClustGeo (top) and GenClustGeo (bottom) algorithms with $\alpha = 0.1$ are highlighted in blue. The letters represent areas of interest which are referred to in the text.}
\label{fig:analysis-ClustGeo-GenClustGeo-map}
\end{figure}

The  GenClustGeo (with connectedness linkage) and ClustGeo algorithms were applied to the data based on $K=3$ risk levels for $\alpha$ between 0 and 1 with a step-size of $0.1$, where the solution for $\alpha = 0$ corresponds to non-spatial clustering. After running each algorithm a post-processing step is applied to split the 3 non-contiguous risk groups into spatially contiguous clusters. A \code{shiny} app \citep{shiny_citation} that provides an interactive visualisation of these results as $\alpha$ changes is available at: \url{https://01a23c41-d49c-a51a-d2ef-939fcf2f172a.share.connect.posit.cloud/}. However, for brevity we only show the spatial cluster maps for $\alpha=0.1$ here, which the simulation study showed was likely to be the optimal value of $\alpha$ for most data sets. These cluster maps are displayed in Figure \ref{fig:analysis-ClustGeo-GenClustGeo-map}, while additional boxplots of the SPR values for the three non-contiguous risk levels for $\alpha\in\{0, 0.1, 0.2, 0.5\}$ are shown in Section 7 of the supplementary material. 

\par

Figure \ref{fig:analysis-ClustGeo-GenClustGeo-map} shows that both algorithms identify a large low risk cluster near the city centre and West End of Glasgow (area A), as well as clusters with a high risk of poor health near Drumchapel (area B) in the north-west and Castlemilk (area C) in the south. Additionally, they both identify a high-risk stringy cluster near Baillieston (area D) in the east of the city, which is nested inside a low risk cluster surrounding Springhill, Mount Vernon and Broomhouse. Whilst some prominent spatial clusters are common to both ClustGeo and GenClustGeo algorithms, it is clear there is a difference in the shape of the clusters identified. Unsurprisingly, the clusters obtained using the ClustGeo algorithm seem to be mostly clumpy, which agrees with our theoretical findings and conclusions from the simulation study. However, the clusters obtained using the GenClustGeo algorithm are more irregularly shaped. One key example of this is towards the right of the map (roughly from Easterhouse to Lambhill) which is dominated by a large cluster for ClustGeo but split into smaller irregularly shaped clusters by GenClustGeo. Visually, these irregularly shaped clusters better reflect the overall distribution of poor health across this north-eastern part of Glasgow. For instance, the cluster of Data Zones near Easterhouse and Wellhouse (area E) has been isolated as a high risk cluster by the GenClustGeo algorithm but for ClustGeo it remains inside a larger cluster with varying SPR values.
\par

Finally, the spatial clusters with a high risk of self-reported poor health near Drumchapel, Castlemilk, Easterhouse and Baillieston identified using the GenClustGeo algorithm all contain Data Zones among the 10\% most deprived in Scotland according to the 2020 Scottish Index of Multiple Deprivation (SIMD) \citep{the_scottish_government_simd_2020}. Unsurprisingly, this highlights that there seems to be a link between deprivation and self-reported poor health. Thus, to improve individuals' health, supportive measures could be targeted to these high-risk and deprived communities.

\section{Discussion}
\label{sec:chp3-discussion}
This paper has investigated the theoretical properties of the important ClustGeo algorithm commonly used for clustering areal spatial data, and has proved that it is morphologically biased towards finding clumpy spatial clusters. These theoretical findings were presented in Section \ref{sec:chp3-ClustGeo-limitations}, and they were re-enforced in a range of real-world contexts by empirical simulation analyses in Section  \ref{sec:chp3-simulation-study}. We then proposed a solution to this bias in the form of an extension called the GenClustGeo algorithm that uses a new connectedness spatial linkage measure, which we demonstrate is morphologically more neutral to cluster shape and size. 

\par

Our empirical simulation analyses showed that our newly proposed GenClustGeo algorithm performs better than the other algorithms we considered at recovering stringy spatial clusters, while performing broadly similarly to the existing ClustGeo algorithm when the clusters are all clumpy. Thus, we recommend the use of GenClustGeo with the new connectedness spatial linkage for spatial areal unit clustering applications, particularly for those where the user has no prior beliefs regarding the size and shape of the spatial clusters in their data. Furthermore, it was clear from the self-reported poor health study in Glasgow that GenClustGeo identified more realistic, irregularly shaped, clusters of poor health, whereas the original ClustGeo algorithm identified mainly clumpy clusters. The main high-risk clusters of poor health identified by GenClustGeo in this study were located in Drumchapel, Castlemilk, Easterhouse and Ballieston, which are all areas among the most deprived in all of Scotland and hence should be targeted for future supportive measures such as healthy lives campaigns. 

\par
A limitation of all of the algorithms considered is that they performed poorly for rare diseases with small cluster separation, due to the noise in the data overwhelming the underlying spatial signal. In this situation a future avenue to consider is the incorporation of weights into the GenClustGeo algorithm, so that areas with more unstable estimates of disease risk, i.e., those with smaller $\{e_i\}$ values, can be down weighted. However, there will naturally come a point where the data are simply too noisy with too small a signal for clusters to  be identified, so we strongly recommended that users visually inspect the data to see if clusters appear to be present before applying any clustering methods.

\par

A further limitation of both the ClustGeo and GenClustGeo algorithms it that they require the specification of a mixing parameter $\alpha$, which we have shown has a large influence on the results. For the GenClustGeo algorithm in particular we have shown that $\alpha=0.1$ appears to be a consistently optimal choice across a wide range of spatial cluster structures, and is thus our recommendation for practitioners to use when applying our algorithm. However, one must bear in mind that if different covariate or spatial dissimilarity and linkage measures are used then a different value of $\alpha$ may be optimal. Thus, another potential direction for future research is to propose a criterion that can adequately select $\alpha$ for any combination of covariate and spatial dissimilarity and linkage measure. 

\par 

Finally, the motivating study presented here only considered a single disease outcome at a specific moment in time, thus requiring a univariate spatial clustering algorithm. However, it would be interesting for policymakers to examine whether the same or different cluster structures are present for multiple diseases, as well as whether these disease-specific structure are static or evolve over time. Thus, future work will extend the  GenClustGeo algorithm to multivariate data, where smoothing constraints are applied in both the spatial and the temporal dimensions. Future work will also examine the algorithm's utility in settings outwith disease mapping, such as in environmental and ecological applications. Additionally, the original ClustGeo algorithm has been applied to geostatistical data \citep{morelli_multidimensional_2025}, so it would be interesting to see how the flexibility of GenClustGeo could be used in other branches of spatial statistics.
\\\\
\textbf{Funding}: The work of the first author was supported by the EPSRC DTP Scholarship. 

\FloatBarrier
\bibliographystyle{abbrvnat} 
\bibliography{references}  

\end{document}


\maketitle

\section{Introduction}
This supplementary material contains additional data analysis, theoretical results and simulation studies not shown in the main paper due to space constraints. Section \ref{sec:eda} presents exploratory analysis for the motivating study of self-reported poor health from across Glasgow, while Section \ref{sec:ahc-pseudo-code} gives pseudo code for implementing agglomerative hierarchical clustering. Section \ref{sec:proofs} provides proofs of  Theorem 1 and 2 from Section 4 of the main paper, while Section \ref{sec:software} outlines the software available in the form of \code{R} to implement the GenClustGeo algorithm.  Finally, Sections \ref{sec:extra-simulation} and \ref{sec:glasgow-analysis} provide additional results from the simulation and real data studies respectively.

\section{Exploratory data analysis}
\label{sec:eda}

\begin{figure}[ht!]
    \centering
    \includegraphics[width=0.8\linewidth]{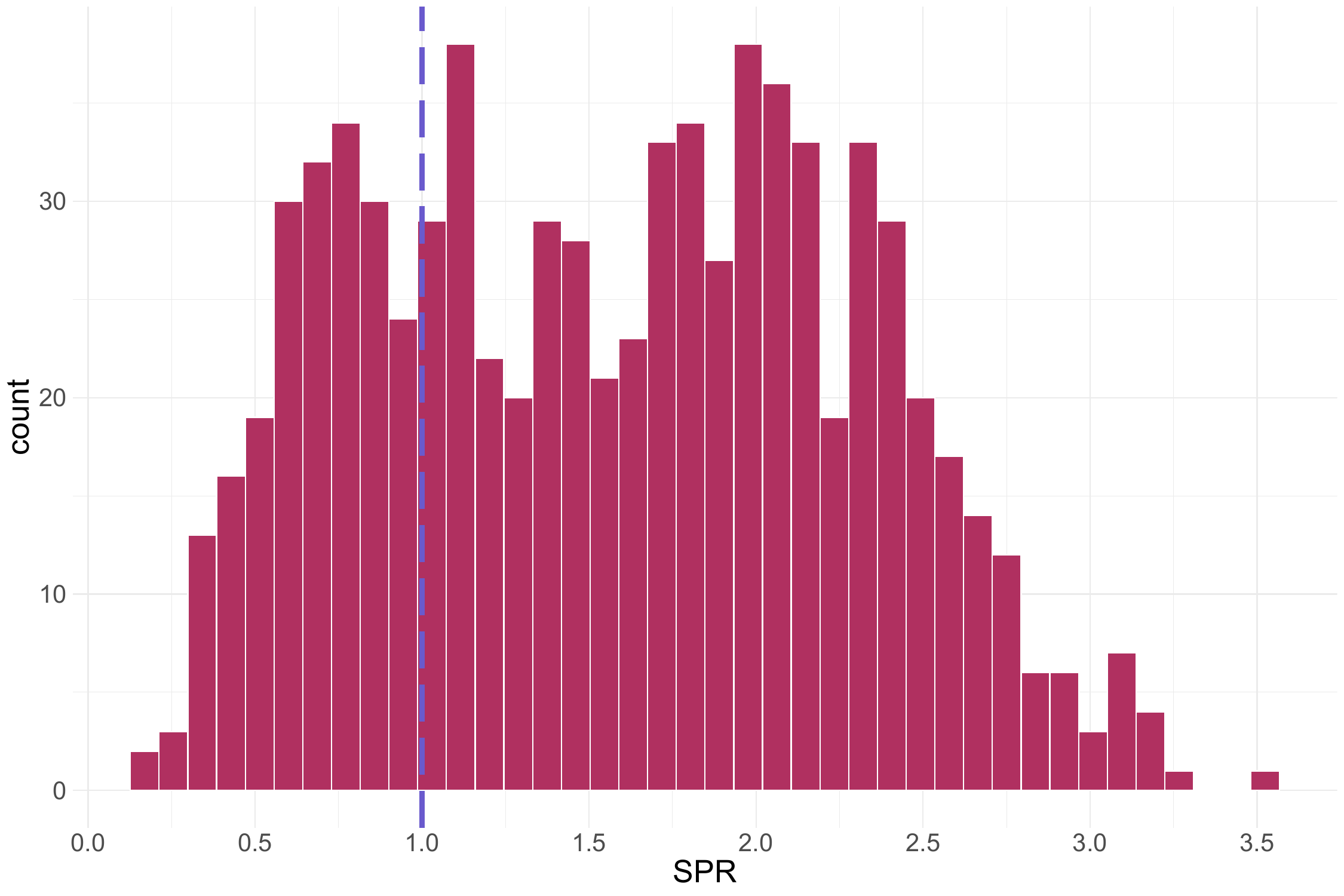}
    \caption{Histogram of the SPR of those living with bad health across the $N = 786$ DZs that make up the city of Glasgow. The vertical dashed line represents an SPR of 1.}
    \label{fig:hist-sprbvb}
\end{figure}

Figure \ref{fig:hist-sprbvb} displays a histogram of the SPR for living in poor health across the $N = 786$ DZs that make up the city of Glasgow. It shows that the mean SPR is  1.58 while approximately 75\% of the DZs have SPRs above one, both of which provide evidence of the \emph{Glasgow Effect} highlighted by \cite{walsh_investigating_2010}. The histogram also appears to be multi-modal, which initially indicates the potential presence of groups in the data. Specifically, there appears to be 2 modes in the SPR distribution, with the first being slightly lower than 1 while the second is around 2. However, from a public health perspective a useful interpretation would be to cluster the DZs into 3 groups corresponding to low, average and high risk areas within the city, with the latter being the one where health campaigns would be targeted. Typically one would expect the average risk group to have an average SPR around 1. However as previously discussed most DZs in Glasgow have an SPR above 1, indicating a higher risk of poor health  than expected after accounting for age-sex demographics. Therefore, the likely interpretation of the 3 groups would be below average, slightly above average and very high compared to nationwide Scotland average risk. 

\par
\begin{figure}[ht!]
    \centering
    \includegraphics[width=0.8\linewidth]{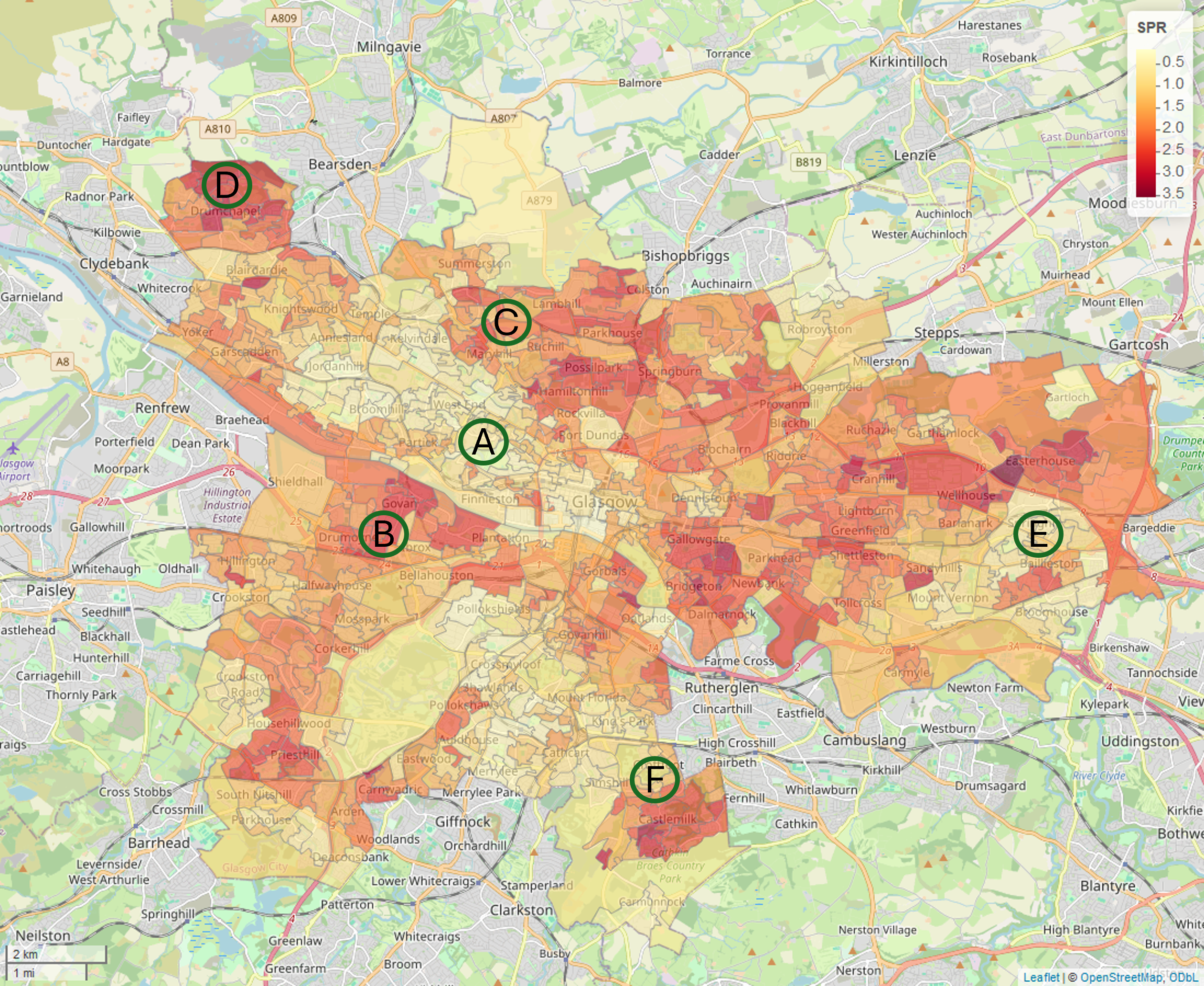}
    \caption{Map of the DZ-level SPRs for those living in poor health across the city of Glasgow. The letters represent areas of interest which are referred to in the text.}
    \label{fig:plot-gla-sprbvb}
\end{figure}

Figure \ref{fig:plot-gla-sprbvb} presents a map of the SPRs for the Glasgow Data Zones, which allows a preliminary identification of potential spatial clusters. It shows that most neighbouring Data Zones have similar SPR values, which is confirmed by a statistically significant ($p$-value of 0.0001) Moran's I statistic \citep{moran_notes_1950} of 0.50 indicating positive spatial autocorrelation. However, a number of spatial clusters are also visually evident in the data, one of which is the low-risk City Centre and West End of Glasgow (roughly between Townhead and Jordanhill) area marked by A. Adjacent to this are high-risk clusters in Govan (area B) and  Maryhill (area C), and as the River Clyde and the River Kelvin separate some of these areas from area A it suggests that physical barriers may be a potential driver of the sizes and shapes of these clusters. Finally, there appears to be a number of other potential spatial clusters, including the high-risk Drumchapel area in the far north-west (area D) that is separated by a main railway line (another physical barrier) from its neighbouring DZs to the south. Castlemilk in the far south (area F) and Ballieston in the east (area E) also appear to be a high-risk clusters surrounded by lower-risk areas, with the latter again bordered to the south by a railway line.

\section{Pseudo code for implementing traditional agglomerative hierarchical clustering}
\label{sec:ahc-pseudo-code}
Algorithm \ref{alg:hac} shows pseudo code for implementing non-spatial agglomerative hierarchical clustering for a chosen linkage measure, $\delta$ which was discussed in Section 3.2 of the main paper. 
\begin{algorithm}[ht!]
\caption{Agglomerative Hierarchical Clustering (AHC)}
\label{alg:hac}
\begin{algorithmic}[1] 
\State Initialise with $\mathcal{P}_N = \{C_N(1),\cdots, C_N(N)\}$.
\For{$K$ in $N,\cdots,2$}
\State Obtain the $K \times K$ dissimilarity matrix  $\Delta$, \Statex \hspace*{5mm}
where $\Delta_{{kl}} =\delta(C_K(k),C_K(l))$.
\State Set $\{s,t\} = \arg\min(\Delta_{{st}})$.
\State Compute the new clustering $\mathcal{P}_{K-1}$ as:
\begin{equation*}
\begin{split}
\mathcal{P}_{K-1} = \{&C_K(1), \cdots, C_K(s-1),C_{K-1}(s),C_{K}(s+1), \cdots, \\ & C_{K}(t-1), C_{K}(t+1),\cdots, C_K(K)\},
\end{split}
\end{equation*}
\hspace*{5mm} where $C_{K-1}(s) = C_K(s) \cup C_K(t)$.
\EndFor
\State Return the $N$ clusterings $\{\mathcal{P}_1, \cdots, \mathcal{P}_N\}$.
\end{algorithmic}
\end{algorithm}
\section{Proofs relating to the morphological biasedness inherent to ClustGeo}
\label{sec:proofs}
\begin{figure}[h]
\centering 
\begin{subfigure}{0.48\textwidth} 
\centering \includegraphics[width=0.7\linewidth]{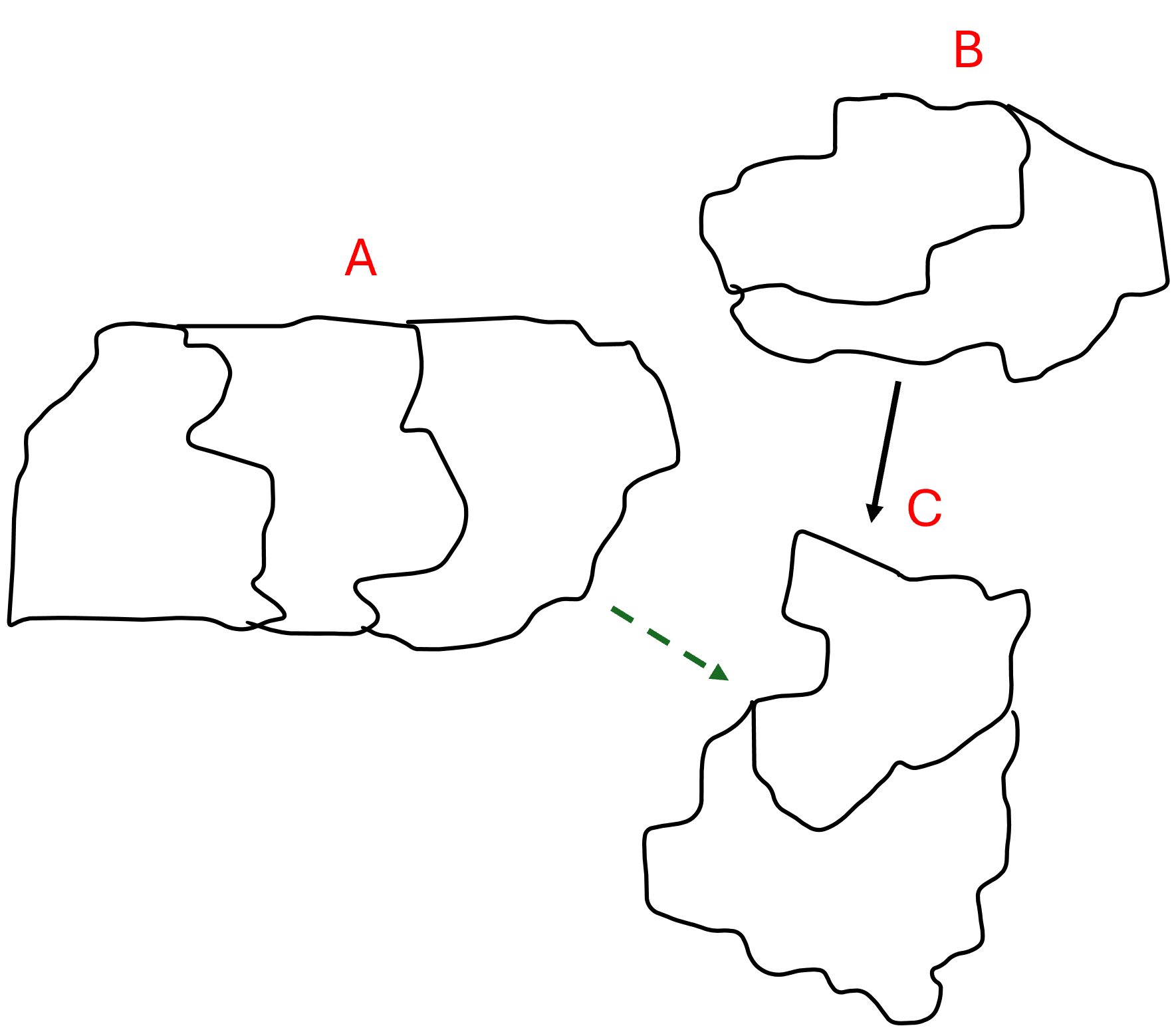} 
\caption{Case 5 example 1}
\label{fig:chp3-case5-ex1}
\end{subfigure} 
\hfill 
\begin{subfigure}{0.48\textwidth} 
\centering \includegraphics[width=\linewidth]{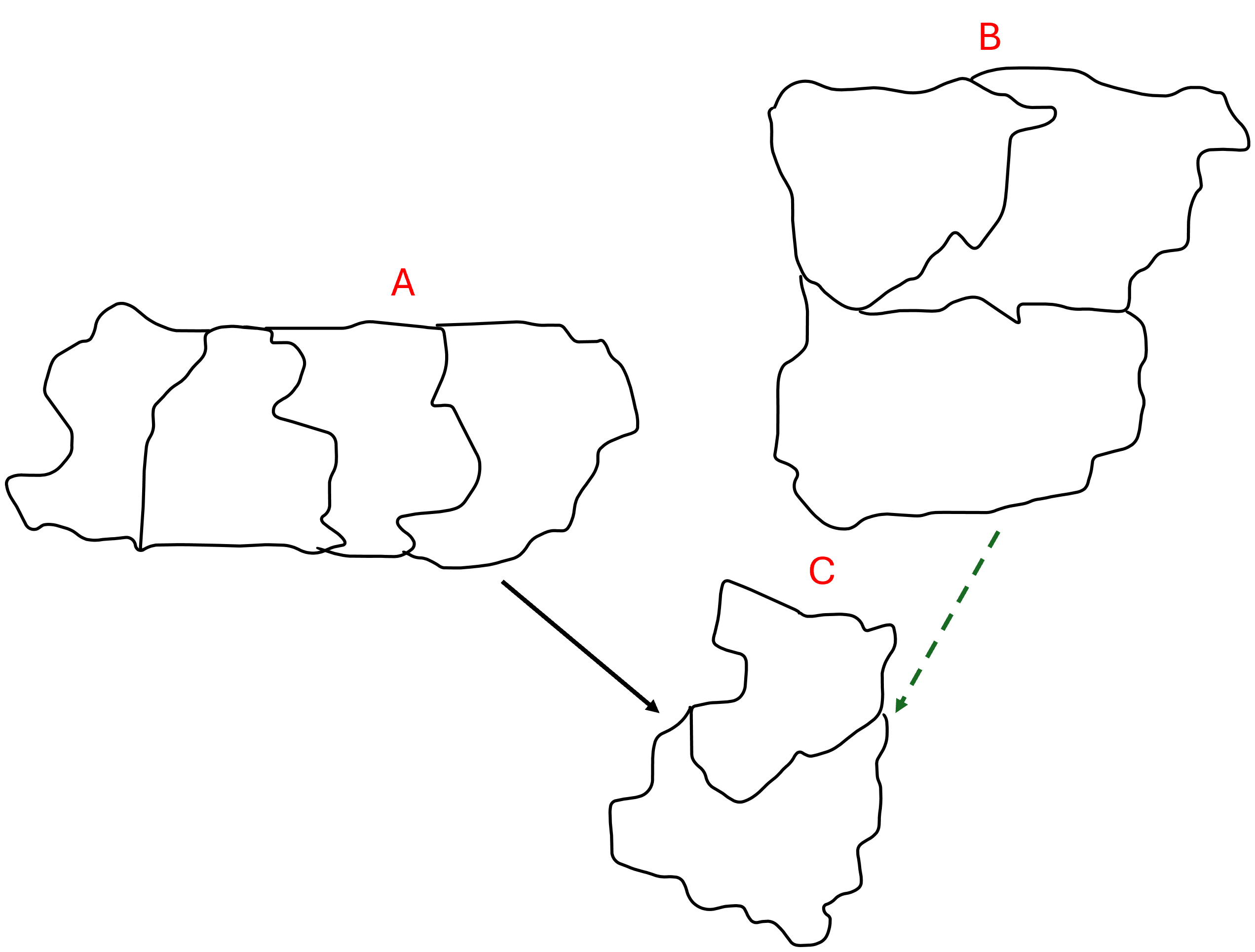} 
\caption{Case 5 example 2}
\label{fig:chp3-case5-ex2}
\end{subfigure} 
\caption{Example illustrations of clusters $A$, $B$ and $C$ for case 5 in Theorem \ref{theorem:merge-disconnected}. As indicated by the arrows, in each instance the merging of clusters $A$ or $B$ with $C$ is being compared with the solid arrow indicating the preferred merge.} 
\label{fig:chp3-case5-example} 
\end{figure}

The proofs of Theorems 1 and 2 from the main paper which outline the morphological biasedness of ClustGeo towards Clumpy clusters are shown in this Section. For ease of presentation, in this section $C_K^{\alpha}(k), C_K^{\alpha}(l)$ and $C_K^{\alpha}(m)$ are written as $A, B$ and $C$ respectively, with $|A|$ denoting the number of observations in cluster $A$. Firstly,  Lemma \ref{lemma:ward-rewrite} illustrates how the number of non-neighbours directly influences Ward's spatial linkage measure.
\begin{lemma}
\label{lemma:ward-rewrite}
Let $A$ and $B$ be two clusters, if $d_1$ is the neighbourhood dissimilarity measure then one can express $\delta_1^{Ward}(A,B)$ as: 
\begin{align*}
\delta_1^{Ward}(A,B)  = \frac{1}{|A|+|B|}\Nmergenonneigh{A}{B}  - \frac{|B|}{|A|(|A| + |B|)}\Nnonneigh{A} 
 \quad- \frac{|A|}{|B|(|A| + |B|)}\Nnonneigh{B},
\end{align*}
where $\Nnonneigh{A} =  \frac{1}{2}\sum_{i \in A}\sum_{j \in A}d_{1,ij}$  and $\Nmergenonneigh{A}{B} = \sum_{i \in A}\sum_{j \in B}d_{1,ij}$.
\end{lemma}
\begin{proof}
One can simplify $I_1(A \cup B)$ as: 
\begin{align*}
    I_1(A \cup B) &= \frac{1}{2|A \cup B|}\sum_{i \in A \cup B}\sum_{j \in A \cup B} d_{1,ij} \\
     &= \frac{1}{2(|A| + |B|)}\bigg[\sum_{i \in A}\sum_{j\in A}d_{1,ij} + \sum_{i \in B}\sum_{j \in B}d_{1,ij} + 2\sum_{i \in A}\sum_{j \in B}d_{1,ij}  \bigg] \\
     &= \frac{1}{|A| + |B|}[\Nnonneigh{A} + 
      \Nnonneigh{B} 
     +\Nmergenonneigh{A}{B}].
\end{align*}
This is justified because the number of pairs for the sum of two objects can be written as:
    $$
    \binom{|A| + |B|}{2} = \binom{|A|}{2} + \binom{|B|}{2} + |A||B|.
    $$
Using the above result we can rewrite $\delta_1^{Ward}(A,B)$ as:
\begin{align*}
    &\delta_1^{Ward}(A, B) = I_1(A \cup B) - I_1(A) - I_1(B) \\
    & =\frac{1}{|A| + |B|}\Nmergenonneigh{A}{B} + \bigg(\frac{1}{|A| + |B|} - \frac{1}{|A|}\bigg)\Nnonneigh{A} 
     + \bigg(\frac{1}{|A| + |B|} - \frac{1}{|B|}\bigg)\Nnonneigh{B} \\
    &= \frac{1}{|A|+|B|}\Nmergenonneigh{A}{B}  - \frac{|B|}{|A|(|A| + |B|)}\Nnonneigh{A} 
   - \frac{|A|}{|B|(|A| + |B|)}\Nnonneigh{B}.
\end{align*}
\end{proof}
\noindent
Lemma \ref{lemma:ward-rewrite} shows that when $d_1$ is the neighbourhood dissimilarity measure, Ward's spatial linkage can be split into three components: the number of non-neighbours between clusters $A$ and $B$, the number of non-neighbours of $A$ and the number of non-neighbours of $B$. This implies that even when $A$ and $B$ are disconnected in space, Ward's spatial linkage has a preference over which clusters are being merged. Theorem \ref{theorem:merge-disconnected} expands on this and for the proof, the following Lemma is required. 
\begin{lemma}
\label{lemma:ward-disc-simplif}
    If clusters $A$ and $B$ are disconnected from another cluster $C$ and $d_1$ is the neighbourhood dissimilarity measure, one can write: 
    \begin{align*}
    \delta_1^{Ward}(A,C) - \delta_1^{Ward}(B,C) &= \frac{{|C|}^2(|A|-|B|)}{(|A| +|C|)(|B|+|C|)}  + 
    \frac{(|B|-|A|)}{(|A|+|C|)(|B|+|C|)}\Nnonneigh{C}  \nonumber \\
    & \quad + \frac{|C|}{|B|(|B|+|C|)}\Nnonneigh{B} - \frac{|C|}{|A|(|A| +|C|)}\Nnonneigh{A}. 
    \end{align*}
\end{lemma}
\begin{proof}
If $A$ and $B$ are disconnected from $C$, one can see $\Nmergenonneigh{A}{C} = |A||C|$ and $\Nmergenonneigh{B}{C} = |B||C|$. Therefore, using Lemma \ref{lemma:ward-rewrite}:
\begin{align*} 
&\delta_1^{Ward}(A,C) - \delta_1^{Ward}(B,C) = \frac{|A||C|}{|A| + |C|} - \frac{|B||C|}{|B| + |C|} \\  & +\frac{|C|}{|B|(|B|+|C|)} \Nnonneigh{B} - \frac{|C|}{|A|(|A|+|C|)} \Nnonneigh{A} + \left( \frac{|B|}{|C|(|B|+|C|)} - \frac{|A|}{|C|(|A|+|C|)} \right) \Nnonneigh{C} \\ &= \frac{|C|^2(|A|-|B|)} {(|A|+|C|)(|B|+|C|)} + \frac{|B|-|A|} {(|A|+|C|)(|B|+|C|)} \Nnonneigh{C} \\ &\quad + \frac{|C|}{|B|(|B|+|C|)} \Nnonneigh{B} - \frac{|C|}{|A|(|A|+|C|)} \Nnonneigh{A}. \end{align*}
\end{proof}
\noindent
Lemma \ref{lemma:ward-disc-simplif} can now be used to prove Theorem \ref{theorem:merge-disconnected} that demonstrates the morphological biasedness of ClustGeo when the clusters are disconnected in space. 
 \begin{theorem}
 \label{theorem:merge-disconnected}
    Let $A$ and $B$ be two clusters that are disconnected from another cluster $C$. If $d_1$ is the neighbourhood dissimilarity measure then the following statements hold: 
    \begin{enumerate}
        \item If $|A| = |B|$ and $\Nnonneigh{A} = \Nnonneigh{B}$, then $\delta_1^{Ward}(A,C) = \delta_1^{Ward}(B,C)$.
        \item If $|A| > |B|$ and $\Nnonneigh{A} = \Nnonneigh{B}$, then $\delta_1^{Ward}(B,C) < \delta_1^{Ward}(A,C)$.
        \item If $|A| = |B|$ and $\Nnonneigh{A} > \Nnonneigh{B}$, then $\delta_1^{Ward}(A,C) < \delta_1^{Ward}(B,C)$. 
        \item If $|A| > |B|$ and $\Nnonneigh{A} < \Nnonneigh{B}$, then $\delta_1^{Ward}(B,C) < \delta_1^{Ward}(A,C)$. 
        \item If $|A| > |B|$ and $\Nnonneigh{A} > \Nnonneigh{B}$, then without further information the size of $\delta_1^{Ward}(A,B)$ relative to $\delta_1^{Ward}(B,C)$ is undetermined. 
    \end{enumerate}
\end{theorem}
\begin{proof}
\textcolor{white}{1} \newline
    \begin{enumerate}
        \item Under the given conditions, it follows from Lemma \ref{lemma:ward-disc-simplif} that $\delta_1^{Ward}(A,C) - \delta_1^{Ward}(B,C) = 0$ and so the result follows.
        \item From Lemma \ref{lemma:ward-disc-simplif}, we have: 
        \begin{align}
        &\delta_1^{Ward}(A,C) - \delta_1^{Ward}(B,C) \nonumber \\ &=  \bigg( \frac{|C|}{|B|(|B|+|C|)} - \frac{|C|}{|A|(|A| +|C|)} \bigg)\Nnonneigh{A}  + \frac{{|C|}^2(|A|-|B|)}{(|A| +|C|)(|B|+|C|)} + \frac{(|B|-|A|)}{(|A|+|C|)(|B|+|C|)}\Nnonneigh{C} \tag{$\dagger$}\label{eq:derivation-ClustGeo-clump-disconencted-dagger} \\       
        &= \frac{|C|(|A| - |B|)(|A| +|B|+|C|)}{|A||B|(|A|+|C|)(|B|+|C|)}\Nnonneigh{A} 
        + \frac{{|C|}^2(|A|-|B|)}{(|A| +|C|)(|B|+|C|)} - \frac{(|A|-|B|)}{(|A|+C|)(|B|+|C|)}\Nnonneigh{C}. \notag 
        \end{align}
        Since the constant term and the term preceding $\Nnonneigh{A}$ are both positive it suffices to show that: 
        $$        
        \frac{|C|(|A| - |B|)(|A| +|B|+|C|)}{|A||B|(|A|+|C|)(|B|+|C|)}\Nnonneigh{A} + \frac{{|C|}^2(|A|- |B|)}{(|A| +|C|)(|B|+|C|)}  
        > \frac{(|A|-|B|)}{(|A|+|C|)(|B|+|C|)}\Nnonneigh{C}.
        $$        
       This is equivalent to: 
       $$
        \frac{|C|(|A|+|B|+|C|)}{|A||B|}\Nnonneigh{A}  + |C|^2  > \Nnonneigh{C}.
        $$
        The inequality holds because:
        $$
        |C|^2 > \binom{|C|}{2} \geq \Nnonneigh{C}.
        $$
        Therefore since $\Nnonneigh{A} \geq 0$ it follows that $\delta_1^{Ward}(A,C) - \delta_1^{Ward}(B,C) >0$ and so $\delta_1^{Ward}(B,C) < \delta_1^{Ward}(A,C)$. 
        \item Again, by applying Lemma \ref{lemma:ward-disc-simplif} one can see:
        $$
        \delta_1^{Ward}(A,C) - \delta_1^{Ward}(B,C)  = \frac{|C|}{|A|(|A|+|C|)}[\Nnonneigh{B} - \Nnonneigh{A}].
        $$
        Since $\Nnonneigh{A} > \Nnonneigh{B}$ it follows that $\delta_1^{Ward}(A,C) < \delta_1^{Ward}(B,C)$.
        \item Since $\Nnonneigh{A} < \Nnonneigh{B}$ by applying Lemma \ref{lemma:ward-disc-simplif} one can see that:
        \begin{align*}
            &\delta_1^{Ward}(A,C) - \delta_1^{Ward}(B,C) \\  &= \frac{{|C|}^2(|A|-|B|)}{(|A| +|C|)(|B|+|C|)}  + \frac{(|B|-|A|)}{(|A|+|C|)(|B|+|C|)}\Nnonneigh{C}  \nonumber \\
            & \quad + \frac{|C|}{|B|(|B|+|C|)}\Nnonneigh{B} - \frac{|C|}{|A|(|A| +|C|)}\Nnonneigh{A} \\
            &> \frac{{|C|}^2(|A|-|B|)}{(|A| +|C|)(|B|+|C|)}  + \frac{(|B|-|A|)}{(|A|+|C|)(|B|+|C|)}\Nnonneigh{C}  \nonumber \\
            & \quad + \frac{|C|}{|B|(|B|+|C|)}\Nnonneigh{A} - \frac{|C|}{|A|(|A| +|C|)}\Nnonneigh{A}.
        \end{align*}
        The expression is now the same as \eqref{eq:derivation-ClustGeo-clump-disconencted-dagger}, so by using the proof from case 2, it follows that $\delta_1^{Ward}(A,C) - \delta_1^{Ward}(B,C) > 0$ and so $\delta_1(B,C) < \delta_1(A,C)$.
        \item One can not determine whether the term: 
        $$
        \frac{|C|}{|B|(|B|+|C|)}\Nnonneigh{B} - \frac{|C|}{|A|(|A|  +|C|)}\Nnonneigh{A}
        $$
        is positive or negative. Thus, without extra restrictions we cannot determine the size of $\delta_1^{Ward}(A,B)$ relative to $\delta_1^{Ward}(B,C)$. 
    \end{enumerate}
\end{proof}  
\noindent
Illustrations for case 1-4 where shown in Figure 3 of the main paper, and the relevant calculations are shown below. 
\begin{enumerate}
    \item Given that, $|A| = 2, |B| = 2, |C| =2$ and $\Nnonneigh{A} = 0, \Nnonneigh{B} = 0$ and $\Nnonneigh{C} = 0$ by using Lemma \ref{lemma:ward-disc-simplif} one can see:
\begin{align*}
    \delta_1^{Ward}(A,C) - \delta_1^{Ward}(B,C) &= \frac{2^2(2-2)}{(2+2)(2+2)} =0.
\end{align*}
This implies that $\delta_1^{Ward}(A,C) = \delta_1^{Ward}(B,C)$ and so there is no preference over whether $A$ and $C$ is merged or $B$ and $C$ is merged. 
\item Given that $|A| = 3, |B| = 2, |C| =2$ and $\Nnonneigh{A} = 0, \Nnonneigh{B} = 0$ and $\Nnonneigh{C} = 0$ by using Lemma \ref{lemma:ward-disc-simplif} one can see:
\begin{align*}
    \delta_1^{Ward}(A,C) - \delta_1^{Ward}(B,C) &= \frac{2^2(3-2)}{(3+2)(2+2)} = \frac{4}{20} >0
\end{align*}
This implies that $\delta_1^{Ward}(A,C) > \delta_1^{Ward}(B,C)$ and so the merging of $B$ and $C$ is preferred. 
\par
\item Given that $|A| = 3, |B| = 3, |C| =2$ and $\Nnonneigh{A} = 1, \Nnonneigh{B} = 0$ and $\Nnonneigh{C} = 0$ by using Lemma \ref{lemma:ward-disc-simplif} one can see:
\begin{align*}
    \delta_1^{Ward}(A,C) - \delta_1^{Ward}(B,C) &= \frac{2^2(3-3)}{(3+2)(2+2)} - \frac{2}{3(3+2)} = -\frac{2}{15} <0
\end{align*}
This implies that $\delta_1^{Ward}(A,C) < \delta_1^{Ward}(B,C)$ and so the merging of $A$ and $C$ is preferred. 
\par
\item Given that $|A| = 3, |B| = 2, |C| =2$ and $\Nnonneigh{A} = 0, \Nnonneigh{B} = 1$ and $\Nnonneigh{C} = 0$ by using Lemma \ref{lemma:ward-disc-simplif} one can see:
\begin{align*}
    \delta_1^{Ward}(A,C) - \delta_1^{Ward}(B,C) &= \frac{2^2(3-2)}{(3+2)(2+2)} + \frac{2}{2(2+2)} = \frac{4}{20} + \frac{2}{8} = \frac{9}{20} >0
\end{align*}
This implies that $\delta_1^{Ward}(A,C) > \delta_1^{Ward}(B,C)$ and so the merging of $B$ and $C$ is preferred. 
\end{enumerate}
For case 5, two examples are shown in Figure \ref{fig:chp3-case5-example} to show that Ward's spatial linkage has different preferences for both scenarios, even though the necessary conditions regarding cluster shape and size are satisfied.
\par
For Example \ref{fig:chp3-case5-ex1}, given that $|A| = 3, |B| = 2, |C| =2$ and $\Nnonneigh{A} = 1, \Nnonneigh{B} = 0$ and $\Nnonneigh{C} = 0$ by using Lemma \ref{lemma:ward-disc-simplif} one can see:
\begin{align*}
    \delta_1^{Ward}(A,C) - \delta_1^{Ward}(B,C) &= \frac{2^2(3-2)}{(3+2)(2+2)} - \frac{2}{3(3+2)} = \frac{4}{20} - \frac{2}{15} = \frac{1}{15} >0.
\end{align*}
This implies that $\delta_1^{Ward}(A,C) > \delta_1^{Ward}(B,C)$ and so the merging of $B$ and $C$ is preferred. For Example \ref{fig:chp3-case5-ex2}, given that $|A| = 4, |B| = 3, |C| =2$ and $\Nnonneigh{A} = 3, \Nnonneigh{B} = 0$ and $\Nnonneigh{C} = 0$ by using Lemma \ref{lemma:ward-disc-simplif} one can see:
\begin{align*}
    \delta_1^{Ward}(A,C) - \delta_1^{Ward}(B,C) &= \frac{2^2(4-3)}{(4+2)(3+2)} - \frac{2}{4(4+2)}(3) = \frac{4}{30} - \frac{6}{24} = -\frac{7}{60} <0.
\end{align*}
This implies that $\delta_1^{Ward}(A,C) < \delta_1^{Ward}(B,C)$ and so the merging of $A$ and $C$ is preferred. 
\par
Theorem \ref{theorem:merge-connected} shown below considers the case when clusters $A$ and $B$ are connected to another cluster $C$ and demonstrates that ClustGeo prefers to form a clumpy cluster in this case. 
\begin{theorem}
\label{theorem:merge-connected}
Suppose that $d_1$ is the neighbourhood dissimilarity measure and $\delta_1^{Ward}$ is Ward's spatial linkage measure. Let $A, B$ and $C$ be clusters such that: $|A| = |B|$, $\Nnonneigh{A} = \Nnonneigh{B}$, 
and $\Nmergenonneigh{A}{C} > \Nmergenonneigh{B}{C}$. It then follows that $\delta_1^{Ward}(B,C) < \delta_1^{Ward}(A,C)$.
\end{theorem}
\begin{proof}
Using Lemma \ref{lemma:ward-rewrite}, one can see:
\begin{align*}
    \delta_1^{Ward}(A,C) - \delta_1^{Ward}(B, C) = \frac{1}{|A| + |C|}\bigg[\Nmergenonneigh{A}{C} - \Nmergenonneigh{B}{C} \bigg] 
    > 0.
\end{align*}
\end{proof}
\section{Implementation of GenClustGeo}
\label{sec:software}
GenClustGeo has been developed and implemented in \code{R} \citep{r_core_team_r_2026}, and the software to implement it is maintained on GitHub at:  \url{https://github.com/mattjparker/GenClustGeo}. GenClustGeo can be implemented for any covariate dissimilarity matrix $\mathbf{D}_0$ and spatial dissimilarity matrix $\mathbf{D}_1$. To aid users in obtaining these, the helper function \code{get.dissimilarity.matrices()} is provided to calculate $\mathbf{D}_0$ and $\mathbf{D}_1$ from a matrix of covariates $\mathbf{X}$, and a vector of geometries obtained from the \texttt{sf} library. The following function implements the GenClustGeo algorithm: 
    $$
    \code{genclustgeo(D0, D1, alpha, cov.linkage, sp.linkage, scale = TRUE)}
    $$
The function has the following inputs:
\begin{itemize}
    \item \code{D0} - The dissimilarity matrix from the $p$ covariates, which can be obtained from the output of \code{get.dissimilarity.matrices}. 
    \item \code{D1} - The dissimilarity matrix from the $N$ spatial locations, which can be obtained from the output of \code{get.dissimilarity.matrices}. 
    \item \code{alpha} - The value of the mixing parameter $\alpha \in [0,1]$.
    \item \code{cov.linkage} - The chosen covariate linkage measure, which can be: \code{Single}, \code{Complete}, \code{Ward}, \code{Centroid} or \code{Average}. Details of these standard linkage measures can be found in Table 4.1 of \cite{everitt_cluster_2011}.
    \item \code{sp.linkage} - The chosen spatial linkage measure, which can be \code{Ward} or \code{Single}. The latter, when used in conjunction with the neighbourhood dissimilarity measure is what we use in the paper and is termed the \emph{connectedness} linkage.
    \item \code{scale} -  Whether or not the covariate and spatial dissimilarity matrices \code{D0} and \code{D1} should be rescaled by dividing them by their maximum value. Defaults to  \code{TRUE}. 
    \end{itemize}
The function outputs an object of the class \code{hclust} with the following components: 
    \begin{itemize}
        \item \code{merge} - An $(N-1) \times 2$ matrix where each row indicates the clusters that have been merged at each stage of the algorithm. A minus sign ``-" indicates that the cluster is a singleton. 
        \item \code{height} - A vector of length $N-1$ indicating the value of the linkage measure at which the clusters are merged. 
        \item \code{labels} - Labels for each of the observations indicated by the row/column names of $\mathbf{D}_0$ and $\mathbf{D}_1$. If left blank, the labels will be the observation numbers. 
        \item \code{order} - A suitable order of the observations for plotting the dendrogram. 
    \end{itemize}
To plot the cluster dendrogram to visually select the number of clusters one can use the function \code{plot()} from the \code{stats} package. In order to obtain a clustering for a given number of clusters, the helper function \code{get.clusters()}  is available and can be used to obtain the non-contiguous and spatially contiguous clusters for a given number of non-contiguous clusters, $K$. To illustrate the use of the algorithm an example data set \code{glasgow.data} and corresponding code (\code{example.analysis.R}) is provided in the above repository.

\par
Within the \code{GenClustGeo} function, the covariate cluster dissimilarity matrix $\Delta_0$ and the spatial cluster dissimilarity matrix $\Delta_1$ are updated using the Lance-Williams recurrence formula \citep{lance_general_1967}. This can be written for the covariate linkage, $\delta_0$ (similar for $\delta_1$), for clusters $A,B$ and $C$ as: 
    $$
    \delta_0(A, B \cup C) = \theta_A \delta_0(A,B) + \theta_B\delta_0(A,C) + \beta \delta_0(B,C) + \gamma|\delta_0(A,B) - \delta_0(B,C)|.
    $$
Where $\theta_A, \theta_B, \beta, \gamma$ are parameters that can be chosen to correspond to a specific linkage measure. For example, to obtain Ward's linkage one would set: 
    $$
    \theta_A = \frac{|A| + |C|}{|A| + |B|+ |C|}, \quad \beta = \frac{-|A|}{|A| + |B| + |C|}, \quad \gamma = 0. 
    $$
 Details of the different choices of parameters to obtain the other standard linkage measures can be found in Table 4.2 of \cite{everitt_cluster_2011}. Once the updated covariate and spatial cluster dissimilarity matrices are calculated, the overall cluster dissimilarity matrix is written as: 
$$
\Delta_{\alpha} = (1-\alpha)\Delta_0 + \alpha\Delta_1,
$$  
using the value of $\alpha$ specified by the user.

\section{Simulation study}
\label{sec:extra-simulation}
This section is split into three parts, the first of which (6.1) displays the second cluster template used in this paper that comprises only clumpy spatial clusters. The remaining two parts present additional simulation study results that: (i) identify an optimal value for the mixing parameter $\alpha$ in the ClustGeo and GenClustGeo algorithms (6.2); and (ii) compare the four clustering algorithms from the main study in the presence of clumpy spatial clusters (6.3).

\subsection{A clumpy spatial cluster template}
\begin{figure}[ht!]
\centering
\includegraphics[width=0.8\linewidth]{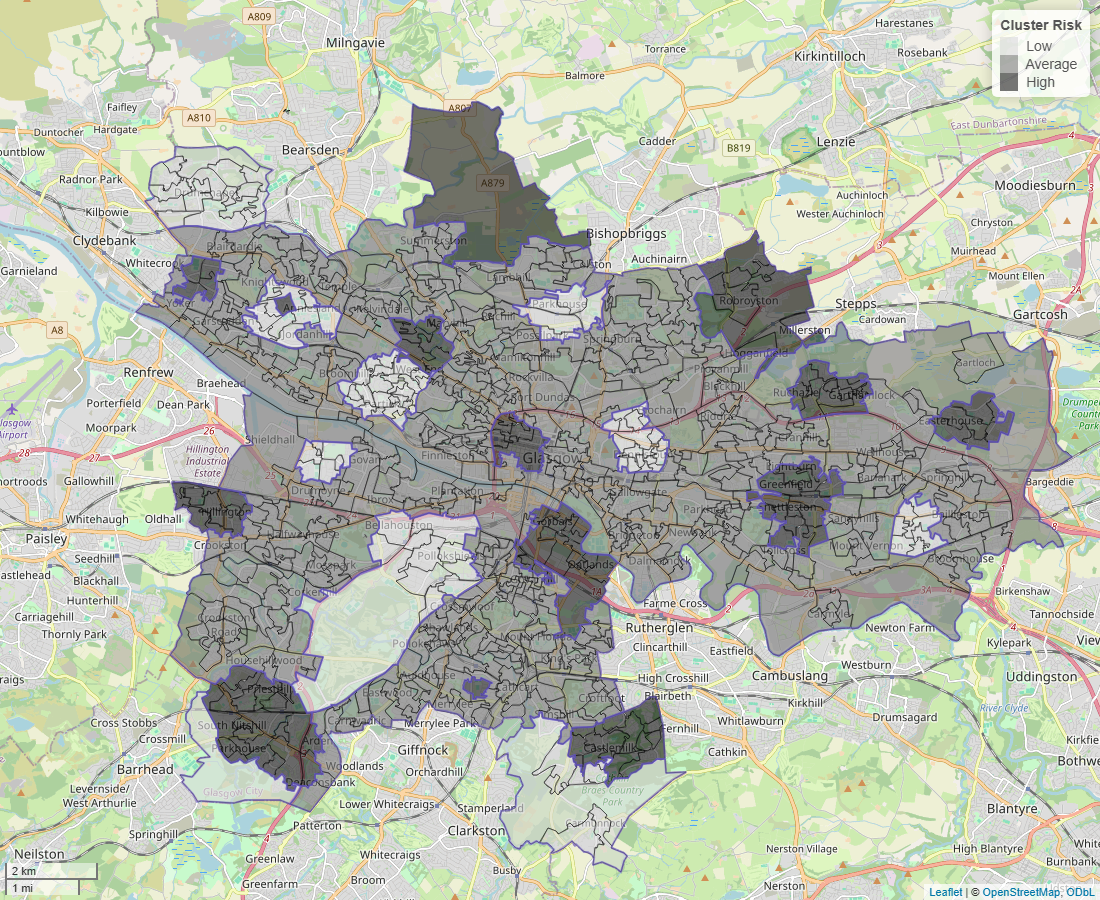}
\caption{True cluster structure containing clumpy spatial clusters. The cluster boundaries are highlighted with a blue border, while the shading denotes whether the cluster is low, average or high risk.}
\label{fig:simulation-clumpy-template}
\end{figure}

The second template used in the simulation study contains only clumpy spatial clusters, and  is shown in Figure \ref{fig:simulation-clumpy-template}. Similar to the stringy template shown in the main paper, it comprises $K=3$ distinct risk levels (low, average and high disease risk) that partition the study region into $K_c = 25$ spatially contiguous clusters. This template is included to assess the performance of the GenClustGeo algorithm with the more morphologically neutral connectedness spatial linkage measure in the presence of clumpy spatial clusters. 

\subsection{Identifying a suitable $\alpha$ for the ClustGeo and GenClustGeo algorithms}
\label{sec:chp3-simulations-best-alpha}
\begin{figure}
\centering
\begin{subfigure}[b]{\textwidth}
\centering
\includegraphics[width=\linewidth]{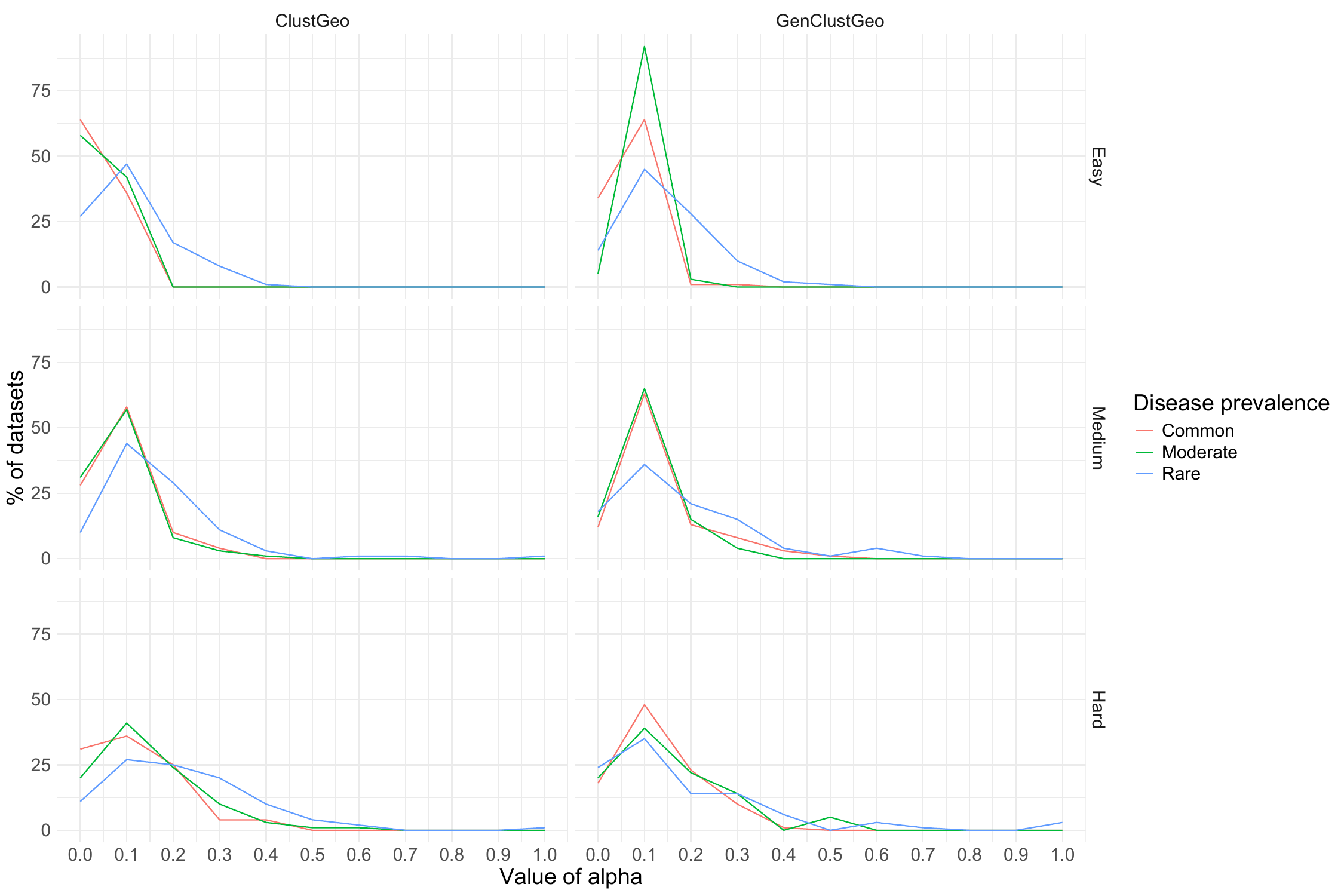}
\caption{Stringy template}
\label{fig:chp3-stringy-best-alpha}
\end{subfigure}
\hfill
\begin{subfigure}[b]{\textwidth}
\centering
\includegraphics[width=\linewidth]{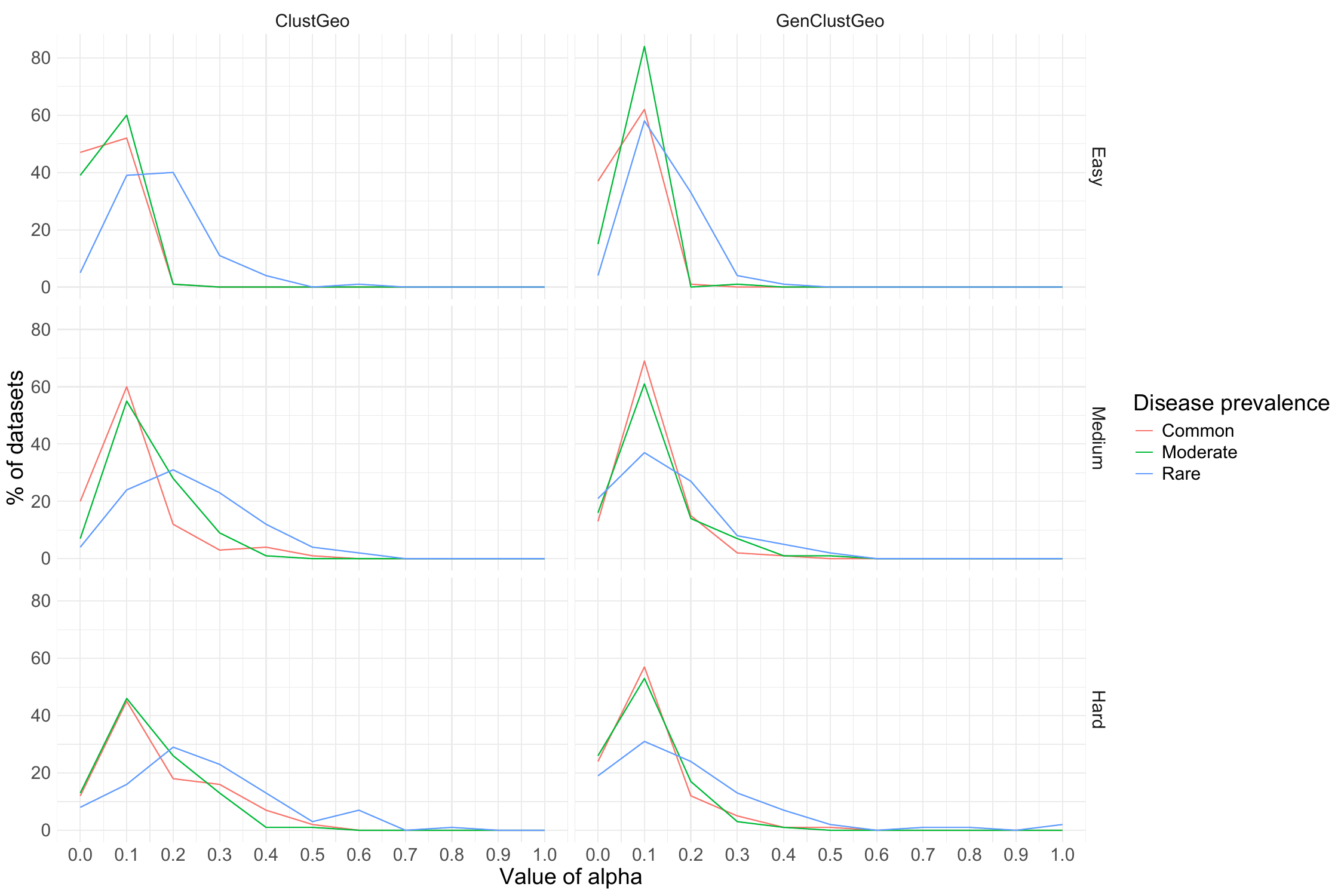}
\caption{Clumpy template}
\label{fig:chp3-clumpy-best-alpha}
\end{subfigure}
\caption{Line plots showing the percentage of the 100 simulated datasets within each scenario that each value of $\alpha$ is optimal for. The results for the ClustGeo algorithm are on the left while those for GenClustGeo are on the right. The results for the stringy and clumpy templates are displayed in panels (a) and (b) respectively. The three rows of figures in each panel relate to the easy, medium and hard cluster separation scenarios, while the three sets of disease prevalence results are presented as different colour lines.}
\label{fig:chp3-stringy-clumpy-best-alpha}
\end{figure}

This second simulation study assesses whether there is a generally optimal value of the spatial mixing parameter $\alpha$ for the ClustGeo and GenClustGeo algorithms, or whether the best varies widely between different datasets. Both algorithms are applied to the 100 simulated datasets generated under both the stringy and clumpy spatial templates, using a range of $\alpha$ values between $0$ to $1$ with a step-size of 0.1. For each simulated dataset and method we consider the optimal value of $\alpha$ as the one that maximises the ARI between the true and estimated cluster structures. The results of this study are presented in Figure \ref{fig:chp3-stringy-clumpy-best-alpha}, which displays the percentage of the 100 simulated datasets within each scenario that each value of $\alpha$ is optimal for. The results for the stringy and clumpy templates are displayed in panels (a) and (b) respectively, and in each panel the results for the ClustGeo algorithm are on the left while those for GenClustGeo are on the right. The three rows of figures in each panel relate to the easy, medium and hard cluster separation scenarios, while the three sets of disease prevalence results are presented as different colour lines. 

\par
The figure shows that small values of $\alpha\in[0,0.4]$ are almost always optimal for both algorithms, with almost no support for larger values across any of the scenarios. This is unsurprising, because at large values of $\alpha$ spatial contiguity dominates the variable to be clustered ($\ln(\text{SPR})$ in this case) in the linkage measure, resulting in spatially contiguous clusters that have little regard for the variable under study.  For our GenGlustGeo algorithm $\alpha=0.1$ performs optimally across all 18 scenarios, as it has the largest ARI values between 31\% and 92\% of the time depending on the scenario with an average of 55.5\%.  

For the original ClustGeo algorithm the situation is slightly more nuanced, with values of $\alpha=\{0, 0.1, 0.2\}$ all being preferred depending on the scenario. When the clusters are easier to identify (more common disease with larger cluster separation) then $\alpha=0$ appears to be optimal (this occurs in 2 scenarios), which is likely to be because the additional spatial constraints are not necessary given the clear cluster structure in the observed data. However, as the clustering challenge gets harder slightly larger values of $\alpha$ become optimal, with $\alpha=0.1$ being optimal in 13 scenarios while $\alpha=0.2$ is optimal in 3 scenarios. The other noticeable trend is that lower values of $\alpha$ appear to be optimal in the stringy template compared to the clumpy one, which is likely to be because Ward's spatial linkage used by ClustGeo is biasing towards clumpy cluster shapes, resulting in its increased importance for this template. Overall then, it appears that for both templates $\alpha = 0.1$ appears to be the most consistently optimal value of the mixing paramter for both the ClustGeo and GenClustGeo algorithms, which is hence the value used in the remaining simulated and real data settings.

\subsection{Results of the main study for the clumpy template}
\begin{figure}[ht!]
\centering
\begin{subfigure}[b]{\textwidth}
\centering
\includegraphics[width=\linewidth]{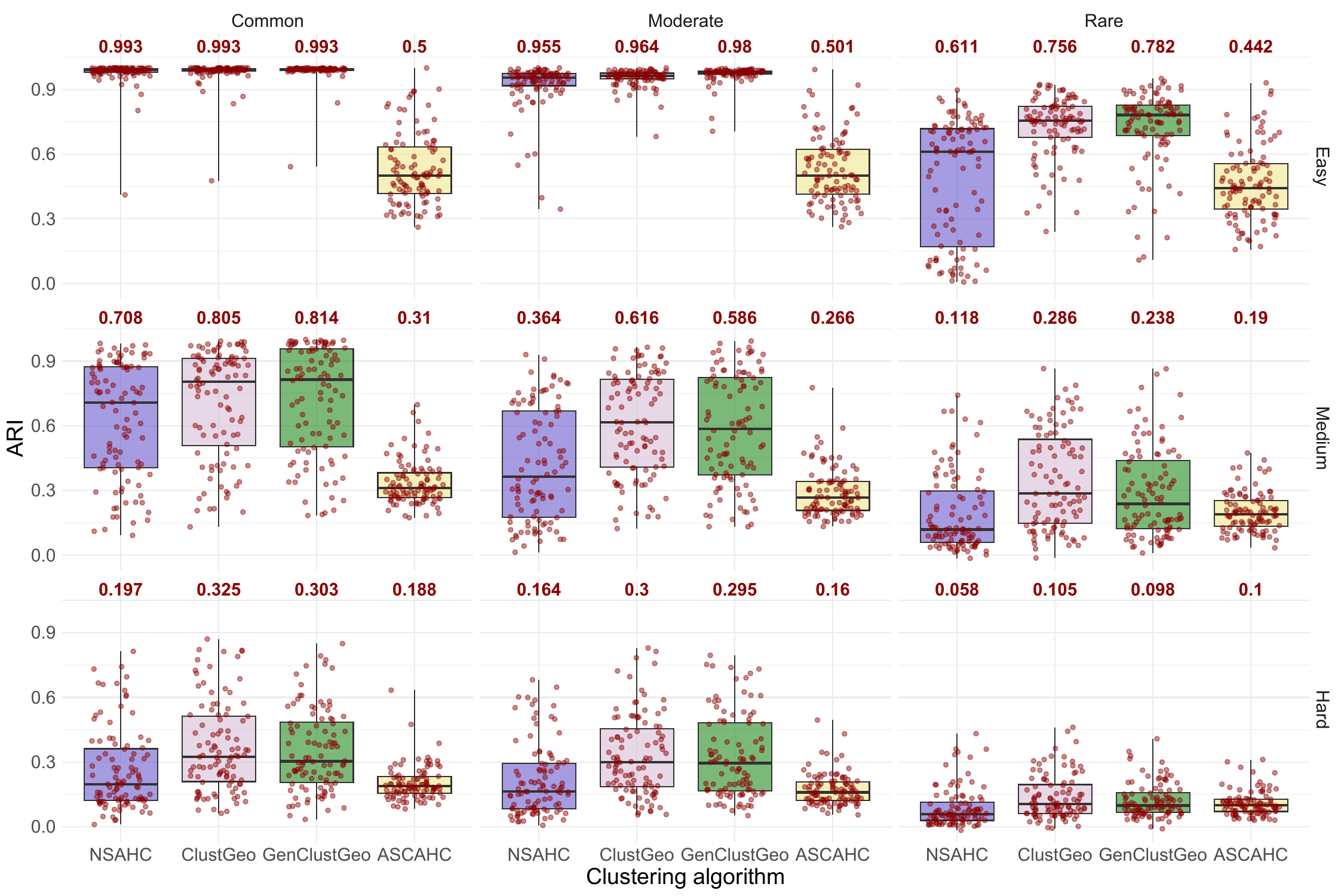}
\caption{Adjusted Rand Index}
\label{fig:chp3-simulations-ARI-clumpy}
\end{subfigure}
\hfill
\begin{subfigure}[b]{\textwidth}
\centering
\includegraphics[width=\linewidth]{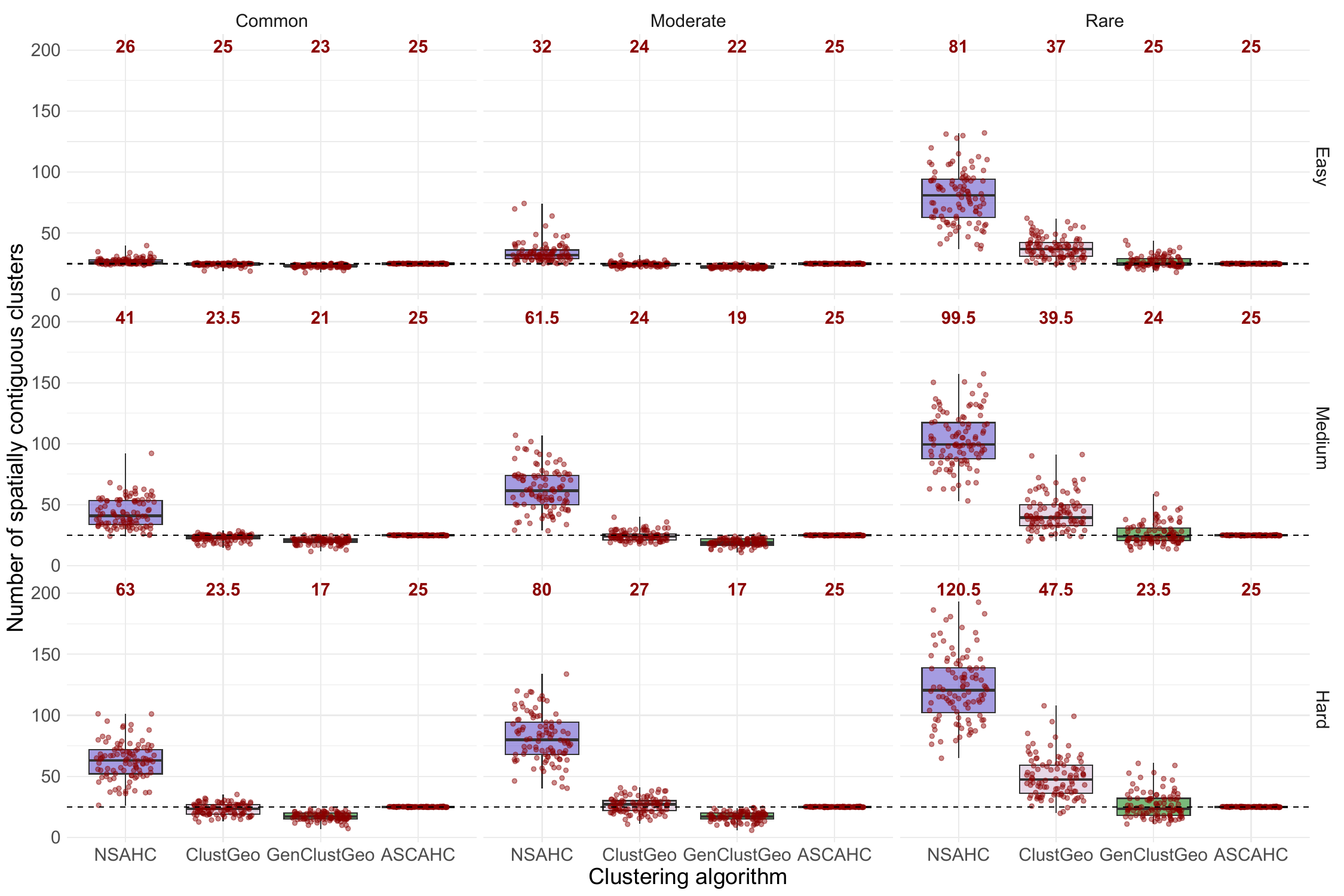}
\caption{Number of spatially contiguous clusters}
\label{fig:chp3-simulations-Kc-clumpy}
\end{subfigure}
\caption{Boxplots presenting the results from the 9 scenarios for the four clustering algorithms (NSAHC, ClustGeo, GenClustGeo and ASCAHC), where the columns relate to different disease prevalences while the rows relate to different cluster separability. Panel (a) displays the adjusted rand index while panel (b) shows the number of spatially contiguous clusters identified. The median ARI and number of spatially contiguous clusters are given in red above each plot. The horizontal dashed line in panel (b) is the true number of clusters at $K_c = 25$.}
\label{fig:chp3-simulations-ARI-kc-clumpy}
\end{figure}

The results for the clumpy spatial template are displayed in Figure \ref{fig:chp3-simulations-ARI-kc-clumpy}, which has the same format as Figure 5 in the main paper and shows both the ARI (comparing truth to estimated cluster structures) and the number of spatially contiguous clusters identified by each algorithm. The figure shows that the results for the clumpy template closely resemble those for the stringy template presented in the main paper, suggesting that our general findings are broadly invariant to cluster shape. Firstly, the non-spatial AHC algorithm (NSAHC) appears to be sub-optimal in terms of cluster identification as measured by the ARI, while massively overestimating the number of spatially contiguous clusters in all but the easiest cases. Secondly, the ASCAHC algorithm generally performs poorly in terms of ARI, although as discussed in the main paper this is due to it splitting the large average risk cluster into multiple smaller clusters rather than an inability to identify the high and low risk clusters. The main difference from the stringy template is that in the presence of clumpy spatial clusters the ClustGeo and GenClustGeo algorithms perform very similarly, with the former having a slightly improved median ARI in five of the nine scenarios compared with the latter that is slightly preferable in three scenarios. This slightly improved performance of ClustGeo in this setting is not surprising, because we have proved that it is biased towards finding clumpy spatial clusters.

\section{Additional results for the Glasgow self-reported poor health study}
\label{sec:glasgow-analysis}
\begin{figure}
    \centering
    \includegraphics[width=1\linewidth]{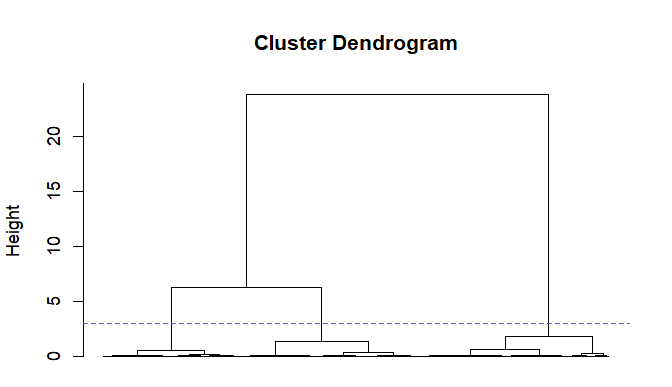}
    \caption{Cluster dendrogram for the Glasgow SPR data from a non-spatial agglomerative hierarchical clustering algorithm with Ward's linkage. The blue dashed line indicates a height where the dendrogram could be cut to obtain a clustering with $K=3$ clusters.}
    \label{fig:cluster-dendogram}
\end{figure}

The choice of $K=3$ risk levels for the Glasgow SPR data is further justified by Figure \ref{fig:cluster-dendogram}, which shows the cluster dendogram from a non-spatial agglomerative hierarchical clustering algorithm with Ward's linkage. The dendrogram highlights that there are only small gaps between the cluster solutions  for between $N$ and 3 clusters, with a sizeable gap between the 3 and 2 cluster solutions. This indicates that 3 clusters appears to be an appropriate choice for these data, which re-enforces our choice of $K=3$ based on epidemiological grounds.

 \par
\begin{figure}
\centering
\begin{subfigure}[b]{\textwidth}
\centering
\includegraphics[width=\linewidth]{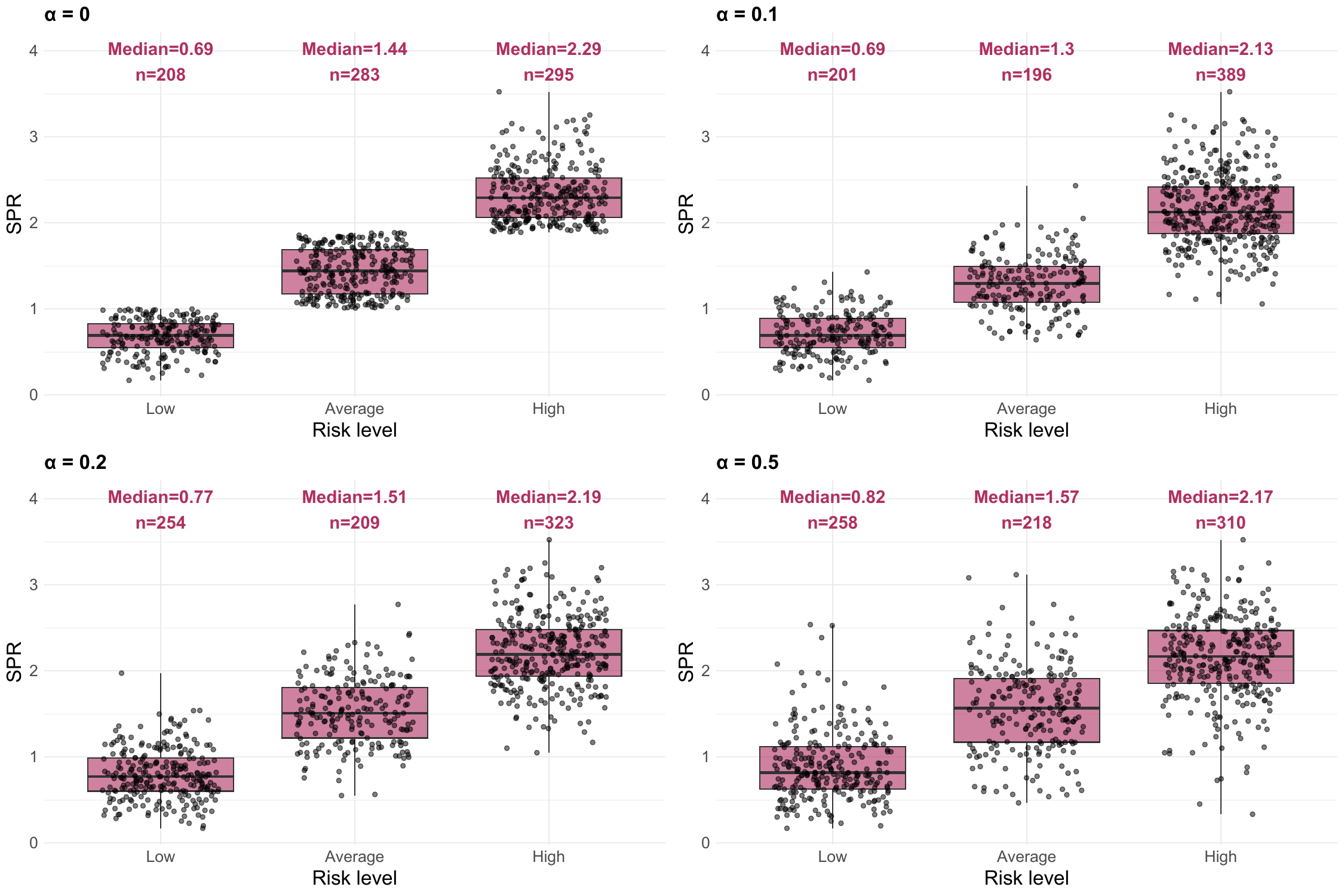}
\caption{ClustGeo}
\label{fig:chp3-analysis-ClustGeo-boxplot}
\end{subfigure}
\hfill
\begin{subfigure}[b]{\textwidth}
\centering
\includegraphics[width=\linewidth]{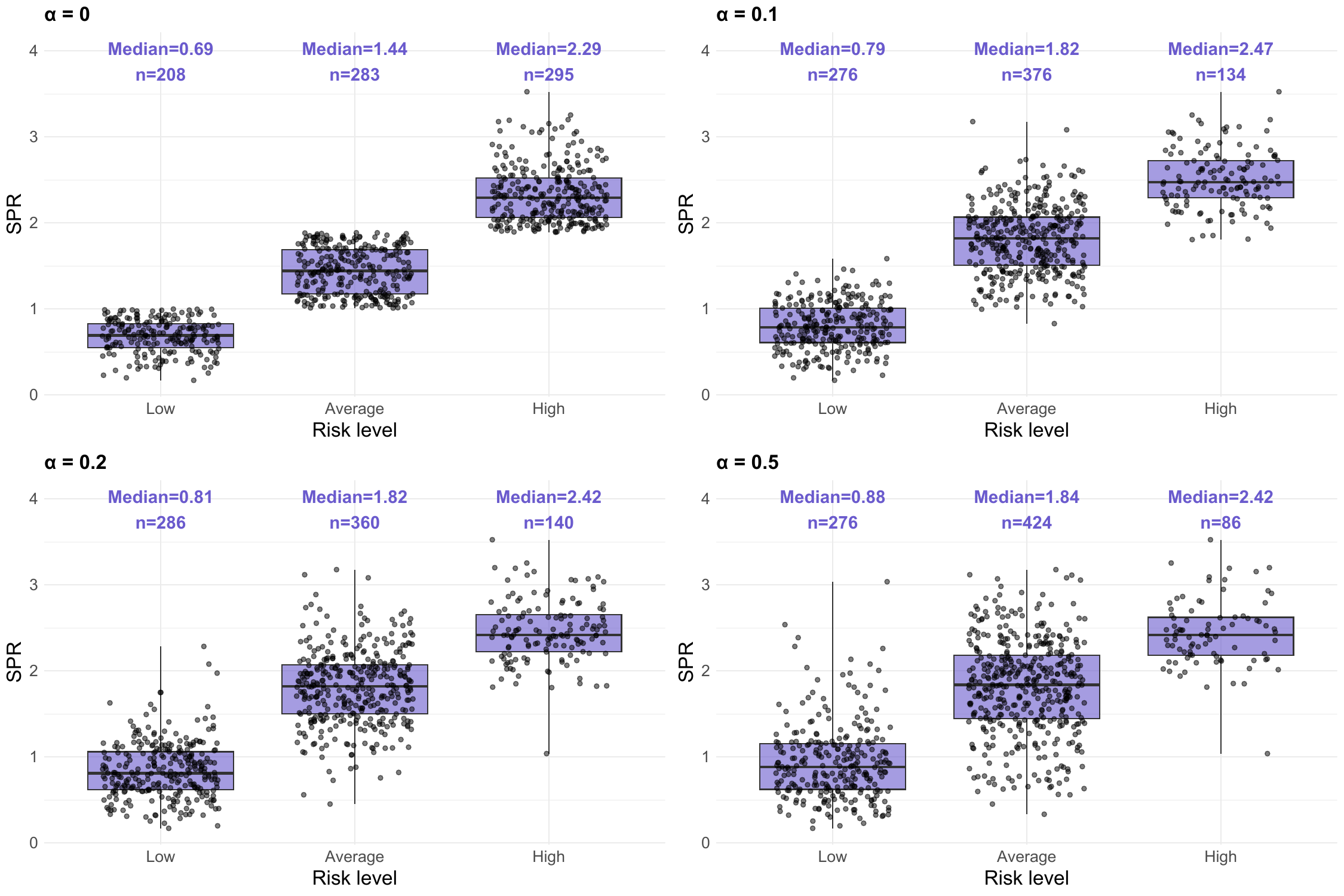}
\caption{GenClustGeo}
\label{fig:chp3-analysis-GenClustGeo boxplot}
\end{subfigure}
\caption{Boxplots (with jittered observations superimposed) of the SPR  data across Glasgow  clustered into  low, average and high risk clusters. The top and bottom panels relate to the ClustGeo and GenClustGeo algorithms respectively, while the four sub-plots in each case relate to $\alpha\in\{0, 0.1, 0.2, 0.5\}$. The median SPR and the number of observations in each cluster is displayed above each sub-plot.}
\label{fig:ClustGeo-GenClustGeo-boxplots}
\end{figure}

In order to see the impact of $\alpha$ on the resulting cluster separation,  both the ClustGeo and GenClustGeo algorithms were applied assuming there are $K=3$ non-contiguous risks levels separately with $\alpha \in \{0,0.1,0.2,0.5\}$. The results are displayed in Figure \ref{fig:ClustGeo-GenClustGeo-boxplots}, which displays boxplots of the results with the individual data points superimposed for clarity. For readability, the clusters have been ordered according to the median $\text{SPR}$ values, and are referred to as the ``Low'', ``Average'' and ``High'' risk clusters. The top and bottom panels relate to the ClustGeo and GenClustGeo algorithms respectively, while the four sub-plots in each case relate to $\alpha\in\{0, 0.1, 0.2, 0.5\}$. The median SPR and the number of observations in each cluster is displayed above each sub-plot. Note that the solution for $\alpha =0$ is identical for both the ClustGeo and GenClustGeo algorithms since they both use Ward's linkage as their covariate linkage measure. 

The figure shows that as $\alpha$ increases the level of overlap between the clusters increases for both algorithms, with only $\alpha=0$ having a clear demarkation between the three sets of SPR values. This is to be expected, because as $\alpha$ increases the covariate similarity is relatively less important and is counter weighted by spatial closeness, resulting in clusters that overlap in their data values. From an epidemiological perspective this is not necessarily a bad result, because the SPR is known to be a noisy estimator of disease risk. As a result, the spatial smoothing and borrowing of strength between neighbouring areas imposed by small positive values of $\alpha$ is likely to result in better cluster identification. This phenomenon was evidenced in the simulation study.  That being said, for bigger values of the mixing parameter, such as $\alpha = 0.5$, there is a large overlap in the SPR values between clusters, which makes the clusters identified much less accurate. Again, see the simulation study for details. 

 The figure also shows  that using a positive $\alpha$ impacts the ClustGeo and GenClustGeo algorithms differently. For ClustGeo, increasing $\alpha$ to 0.1 seems to result in a similar interpretation of the groups to $\alpha=0$, with their median SPR values not changing too much. However, for GenClustGeo, the extra smoothing from increasing $\alpha$ slightly seems to have more impact, with less observations in the ``High'' risk cluster and more observations in the ``Average'' risk cluster. For GenClustGeo, this seems to change the interpretation of the groups to ``Low'', ``High'' and ``Very High'' risk clusters, which given the distribution of the SPR values across Glasgow is not unreasonable. 

\FloatBarrier
\bibliographystyle{abbrvnat} 
\bibliography{references}